\documentclass[trackchanges,twocolumn,twocolappendix]{aastex701}
\shorttitle{Two Origins of the Radial Chevrons}
\shortauthors{Zhu et al.}
\usepackage{amsmath}
\usepackage{amssymb}
\usepackage{xcolor}
\usepackage{graphicx}
\usepackage{booktabs}
\usepackage{multirow}
\allowdisplaybreaks
\graphicspath{{./}{figures/}}

\newcommand{\gaia}{{\it Gaia}}
\newcommand{\kms}{km\,s$^{-1}$}
\newcommand{\kmskpc}{km\,s$^{-1}$\,kpc$^{-1}$}
\newcommand{\feh}{\rm{[Fe/H]}}
\newcommand{\mh}{\rm{[M/H]}}
\newcommand{\kpc}{\rm{kpc}}
\newcommand{\lz}{$L_{z}$}

\begin{document}

\title{Radial chevrons in the Milky Way: not driven by mergers or bar resonance alone}

\author{Hai Zhu}
\email{dormant-eyes@sjtu.edu.cn}
\affiliation{Tsung-Dao Lee Institute, Shanghai Jiao Tong University, Shanghai 201210, People's Republic of China}
\affiliation{Department of Astronomy, School of Physics and Astronomy, Shanghai Jiao Tong University, 800 Dongchuan Road, Shanghai 200240, People's Republic of China}
\affiliation{State Key Laboratory of Dark Matter Physics, School of Physics and Astronomy, Shanghai Jiao Tong University, Shanghai 200240, People's Republic of China}
\affiliation{Key Laboratory for Particle Astrophysics and Cosmology (MOE) / Shanghai Key Laboratory for Particle Physics and Cosmology, Shanghai 200240, People’s Republic of China}
\affiliation{Institute of Astronomy, University of Cambridge, Madingley Road, Cambridge CB3 0HA, UK}
\author{Juntai Shen}
\email[show]{jtshen@sjtu.edu.cn}
\affiliation{Department of Astronomy, School of Physics and Astronomy, Shanghai Jiao Tong University, 800 Dongchuan Road, Shanghai 200240, People's Republic of China}
\affiliation{State Key Laboratory of Dark Matter Physics, School of Physics and Astronomy, Shanghai Jiao Tong University, Shanghai 200240, People's Republic of China}
\affiliation{Key Laboratory for Particle Astrophysics and Cosmology (MOE) / Shanghai Key Laboratory for Particle Physics and Cosmology, Shanghai 200240, People’s Republic of China}
\author{Rui Guo}
\email{guorui13@nao.cas.cn}
\affiliation{National Astronomical Observatories, Chinese Academy of Sciences, Beijing 100012, China}
\author{Iulia T. Simion}
\email{isimion@shnu.edu.cn}
\affiliation{Shanghai Key Lab for Astrophysics, Shanghai Normal University, 100 Guilin Road, Shanghai, 200234, People's Republic of China}
\author{Xiang-Xiang Xue}
\email{xuexx@nao.cas.cn}
\affiliation{CAS Key Laboratory of Optical Astronomy, National Astronomical Observatories, Chinese Academy of Sciences, Beijing 100101, People's Republic of China}
\affiliation{Institute for Frontiers in Astronomy and Astrophysics, Beijing Normal University, Beijing 102206, People's Republic of China}
\author{Vasily Belokurov}
\email{vasily@ast.cam.ac.uk}
\affiliation{Institute of Astronomy, University of Cambridge, Madingley Road, Cambridge CB3 0HA, UK}
\begin{abstract}
Chevron-like overdensities in the radial phase-space $(r,v_{r})$ of the Milky Way's kinematic halo have been attributed either to phase-mixed merger debris or to resonant trapping by a decelerating bar. Using the Gaia Radial Velocity Spectrograph (RVS) sample with XP metallicities in the radial range $r\in[4,16]$~\kpc, we quantify the asymmetry of the chevrons comprising stars with low angular momentum ($|L_{z}|<500$~\kpc~\kms) about $v_{r}=0$ with a noise-debiased global causticality $C$. Prograde chevrons are asymmetric ($C=0.54\pm0.02$), with more stars with $v_{r}<0$, whereas retrograde chevrons are symmetric ($C=0.10\pm0.08$). The asymmetry is carried by metal-rich prograde stars ($-1<{\feh}<-0.25$, $C\approx0.8$), while metal-poor chevrons are symmetric for both prograde and retrograde stars. In N-body simulations of an ancient Gaia-Sausage-Enceladus (GSE)-like merger, with and without a recent Virgo Radial Merger (VRM)-like merger, the asymmetry of the debris and the perturbed host decays to $C\lesssim0.1$ within $\sim2$--$3$~Gyr of each merger. Mergers therefore account for the symmetric chevrons but cannot sustain the prograde asymmetry. In test-particle simulations, only a bar forming with a high initial pattern speed and decelerating slowly ($\eta\approx0.003$) produces significant asymmetric chevrons, while steadily rotating and rapidly decelerating bars form much weaker asymmetric chevrons. We suggest that the symmetric chevrons are related to phase-mixed accreted debris, while the asymmetric prograde chevrons are formed by heated in-situ stars trapped by the decelerating bar. The asymmetry then constrains the bar's history and does not require a recent merger. However, the predicted asymmetry is weaker than observed, and the predicted retrograde resonant chevron is not observed.
\end{abstract}

\keywords{Galaxy: stellar halos -- Galaxy: stellar disks -- Galaxy: kinematics and dynamics}

\section{Introduction}
\label{sec:intro}

In the $\Lambda$CDM paradigm, the Milky Way's halo is formed through hierarchical mergers of smaller satellite galaxies \citep{WR_1978}. The debris from the earliest mergers has had the longest time to phase-mix and forms the primary component of the Galactic halo. In contrast, the remnants of more recent mergers remain less mixed and contribute to the halo as substructures. The most significant of these, possibly the last major merger of the Milky Way, is the Gaia-Sausage-Enceladus (GSE) tidal debris, which dominates the local stellar halo \citep{Helmi_2018, Belokurov_2018b}. Additionally, some in-situ components contribute to the stellar halo due to internal or external perturbations. These include Splash, which refers to the heated high-$\alpha$ disk of the Galaxy \citep{Bonaca_2017, DiMatteo_2019, Gallart_2019, Belokurov_2020, Liao_2024}; Aurora, denoting the pre-disk quasi-spheroidal early Galaxy \citep{Belokurov_2022b, conroy_2024}; and Eos, a new in-situ halo component that originated from the gas associated with the GSE \citep{Myeong_2022, Davies_2025,  Zhang_2026}.

The kinematics and chemical abundances of stars provide essential insights into the discovery of substructures within the Milky Way's halo, such as the elongated overdensity observed in the $v_{r}-v_{\phi}$ (spherical) space of the GSE \citep[e.g.][]{Chiba_2000, Brook_2003, Meza_2005, Nissen_2010, Belokurov_2018b}. These characteristics also serve as robust evidence for tracing the Milky Way's formation within the framework of Galactic Archeology \citep[e.g.][]{Helmi_2020}. As the Milky Way co-evolves with its substructures, these substructures can reveal sequences of perturbations caused by phase mixing and dynamical friction. Notably, \citet{Belokurov_2022} presented the first observational evidence for a sequence of folds in the radial phase-space of the Milky Way's kinematic stellar halo, commonly called the chevrons or caustics.

\citet{Belokurov_2022} identified these chevrons utilizing the Radial Velocity Spectrograph (RVS) sample \citep{Katz_2023} in Gaia DR3 \citep{GaiaDR3}. They selected all stars with low angular momentum ($|L_{z}=xv_{y}-yv_{x}|<500$~\kpc~\kms) and found chevron features in both metal-poor (${\feh}<-0.7$) and metal-rich (${\feh}>-0.7$) stars in the radial phase-space. The formation mechanisms of these chevrons are still being explored, with merger-driven and bar resonance-driven scenarios being proposed in some previous work \citep[e.g.][]{Quinn_1984, Bullock_2005, Belokurov_2022, Dillamore_2023, Dillamore_2024,Dillamore_2025}.

The chevron features seen in the radial phase-space can form due to a merger, as first illustrated by \citet{Quinn_1984} to explain the shell structures of elliptical galaxies. By comparing the Au5 galaxy of the Auriga simulations and an N-body simulation of a GSE-like merger with the observed chevrons, \citet{Belokurov_2022} linked the formation of these chevrons to the debris from the GSE merger. Both external and internal perturbations can influence the chevrons formed by such debris. For example, the perturbations caused by subhalos and the presence of a galactic bar may hasten the mixing of the chevron structures \citep{Davies_2022, Davies_2023}. 

\citet{Donlon_2024} found that the observed chevrons exhibit a positive caustic velocity ($v_{r}$ at the turning point of the chevrons). Chevrons formed by ancient mergers become well mixed due to phase mixing and are symmetric with respect to the horizontal line $v_{r}=0$ in the radial phase-space at present. This aligns with previous studies suggesting that the debris from satellite mergers becomes well-mixed within a few Gyr after the collision with the host galaxy's disk \citep[e.g.][]{Villalobos_2008}. In contrast, chevrons resulting from recent mergers retain their asymmetry for about $1$--$3$~Gyr after the merger event. Therefore, the authors propose that the observed chevrons are more likely associated with a recent merger, specifically the Virgo Radial Merger (VRM) within the last $3$ Gyr \citep{Donlon_2020, Donlon_2024}, rather than the ancient GSE merger $8$--$10$~Gyr ago \citep{Sahlholdt_2019, Bignone_2019, Bonaca_2020}. Unmixed substructures in the inner halo, such as the Hercules Aquila Cloud (HAC) and the Virgo Overdensity (VOD), may also contribute to the chevrons: the radial velocity distribution of HAC stars shows two additional peaks at large velocities, which N-body simulations attribute to radial-merger debris seen along the sides of the chevrons \citep{Iulia_2018}. Furthermore, \citet{Hunt_2023} demonstrated that external perturbations can induce spiral features in the $v_{R}-\Delta R$ (cylindrical) phase-space (where $\Delta R = R-R_{g}$) that could correspond to the chevron structures.

However, a merger or accretion event cannot explain the existence of metal-rich chevrons. \citet{Dillamore_2023} demonstrated that halo stars trapped in resonant orbits by a steadily rotating galactic bar create specific chevrons in the radial phase-space, corresponding to the horizontal ridge overdensity observed in $E-${\lz} space. This finding aligns well with one of the chevrons identified by \citet{Belokurov_2022}. Additionally, they discovered that the resonance associated with a decelerating bar could account for the formation and asymmetry of these chevrons, since all stars on bar resonant orbits exhibit negative $v_{r}$ in the solar neighborhood. Consequently, the chevrons identified in the local sample could be used to constrain the properties of the bar, such as its pattern speed and deceleration rate, rather than the merger history of the Milky Way, as noted in \citet{Dillamore_2024}.

In this work, we show that the chevrons observed in the inner region of the Milky Way ($4~${\kpc}~$<r<16~${\kpc}) have two distinct origins. We find that chevrons revealed by stars with low angular momentum ($|L_{z}|<500$~\kpc~\kms) in the RVS sample from Gaia DR3 are asymmetric with respect to the horizontal line $v_{r}=0$ in the radial phase-space for prograde stars (more stars have negative $v_{r}$), while symmetric for retrograde stars. The asymmetry is carried by metal-rich prograde stars ($-1<{\feh}<-0.25$), whereas metal-poor chevrons are symmetric for both prograde and retrograde stars. We compare the chevrons formed by a single GSE-like merger and by multiple mergers (including both merger debris and in-situ stars) in N-body simulations, as well as those generated by bar resonance in test-particle simulations following \citet{Dillamore_2024} and in N-body simulations with self-consistent bars, against the observed chevrons. The asymmetries induced by mergers decay within a few Gyr after the merger, whether the merger is ancient or recent. Mergers can therefore account for the symmetric chevrons, but not for the persistent asymmetry of the prograde ones. In contrast, a bar that forms with a high initial pattern speed and decelerates slowly traps kinematically hot stars into resonant orbits and produces asymmetric chevrons for both prograde and retrograde stars, whereas a steadily rotating bar or a rapidly decelerating bar forms much weaker asymmetric chevrons.

Additionally, it is essential to note that the commonly used method for distinguishing between disk stars and halo stars, i.e. the angular momentum constraint, is inadequate. While this approach effectively reduces the number of disk stars compared to halo stars, a considerable number of disk stars with low angular momentum remain in the sample, since the galactic disk \citep[$5\times10^{10}~M_{\odot}$,][]{Bland-Hawthorn_2016} is much more massive than the stellar halo \citep[$1.3\times10^{9}~M_{\odot}$,][]{Deason_2019, Mackereth_2020}. These dynamically heated disk stars, such as the Splash, display halo-like kinematics but are more metal-rich than the accreted debris. Therefore, the kinematic halo must be divided by metallicity as well as by the sense of rotation to identify which stars form the chevrons.

This paper is organized as follows: In Section~\ref{sec:data}, we present the distributions in $(r,v_{r})$ phase-space of the Gaia DR3 RVS sample with different kinematic and metallicity cuts, and define the asymmetry of the chevrons. We utilize N-body simulations to mimic a single GSE-like merger and multiple mergers in Section~\ref{sec:mergers}. Chevrons formed by bar resonance in test-particle simulations are shown in Section~\ref{sec:bar}. Section~\ref{sec:evolution} compares the time evolution of the asymmetry predicted by both mechanisms with the observations. Discussions and conclusions are presented in Sections~\ref{sec:discussion} and \ref{sec:conclusions}, respectively.

\section{Chevrons in the Gaia DR3 RVS Sample}
\label{sec:data}

\subsection{Gaia DR3 RVS Sample}
\label{sec:sample}

The RVS \citep{Katz_2023} sample from Gaia DR3 \citep{GaiaDR3} provides radial velocity measurements for nearly 33.8 million objects with geometric distances estimated by \citet{Bailer-Jones_2021}. From this dataset, we select stars with a relative parallax measurement precision of $\varpi/\sigma_{\varpi}>10$, resulting in 25,927,464 stars. The metallicity of these stars, denoted as {\mh}, is derived from photometry. However, the $\mathtt{gspphot}$ metallicities are strongly biased \citep{Belokurov_2022}. Therefore, we utilize the metallicity ({\feh}) estimated from Gaia BP/RP spectra \citep{Zhang_2023}. We select stars with $\mathtt{quality\_flags}<8$ and $\mathtt{feh\_confidence}>0.5$, which leads to 18,615,593 stars in total. We apply the geometric distances estimated by \citet{Bailer-Jones_2021} for this study. Additionally, we test the distances obtained by inverting their parallax measurements, which have been corrected for Gaia's zero-point offset. Both distance estimates yield nearly consistent results.

The coordinate system adopted in this paper is the Galactocentric spherical coordinate system ($r,\theta,\phi$), with axes pointing outward, to the north Galactic pole and to the Galactic rotation, respectively. We adopt a solar distance to the Galactic center of $R_{0} = 8.122$~{\kpc} \citep{2018Gravity} and a solar vertical height of $z_{\odot} = 20.8$~pc \citep{Bennett_2018}, with a solar motion of ($+12.9, +245.6, +7.78$)~{\kms} in the Galactocentric Cartesian coordinates \citep{Reid_2004,2018Gravity, Drimmel_2018}. We utilize the {\tt python} package \texttt{astropy} \citep{Price-Whelan_2018} to transform the astrometric measurements of proper motions ($\mu_{\alpha},\mu_{\delta}$) and $v_{\mathrm{los}}$ to the kinematic information in the spherical coordinates.

We keep the 18,608,586 stars with $4~{\kpc}<r<16$~\kpc, 95\% of which lie within 3.5~\kpc\ of the Sun, and split each of the four populations (low or high $L_{z}$, prograde or retrograde) into seven {\feh} bins with edges at $-2.5$, $-1.5$, $-1.25$, $-1$, $-0.75$, $-0.5$, $-0.25$ and $0$. Bins with fewer than 500 stars are not analyzed.

\subsection{Measuring the Asymmetry of the Chevrons}
\label{sec:metric}
\begin{figure*}[t]
    \centering
    \includegraphics[width=\textwidth]{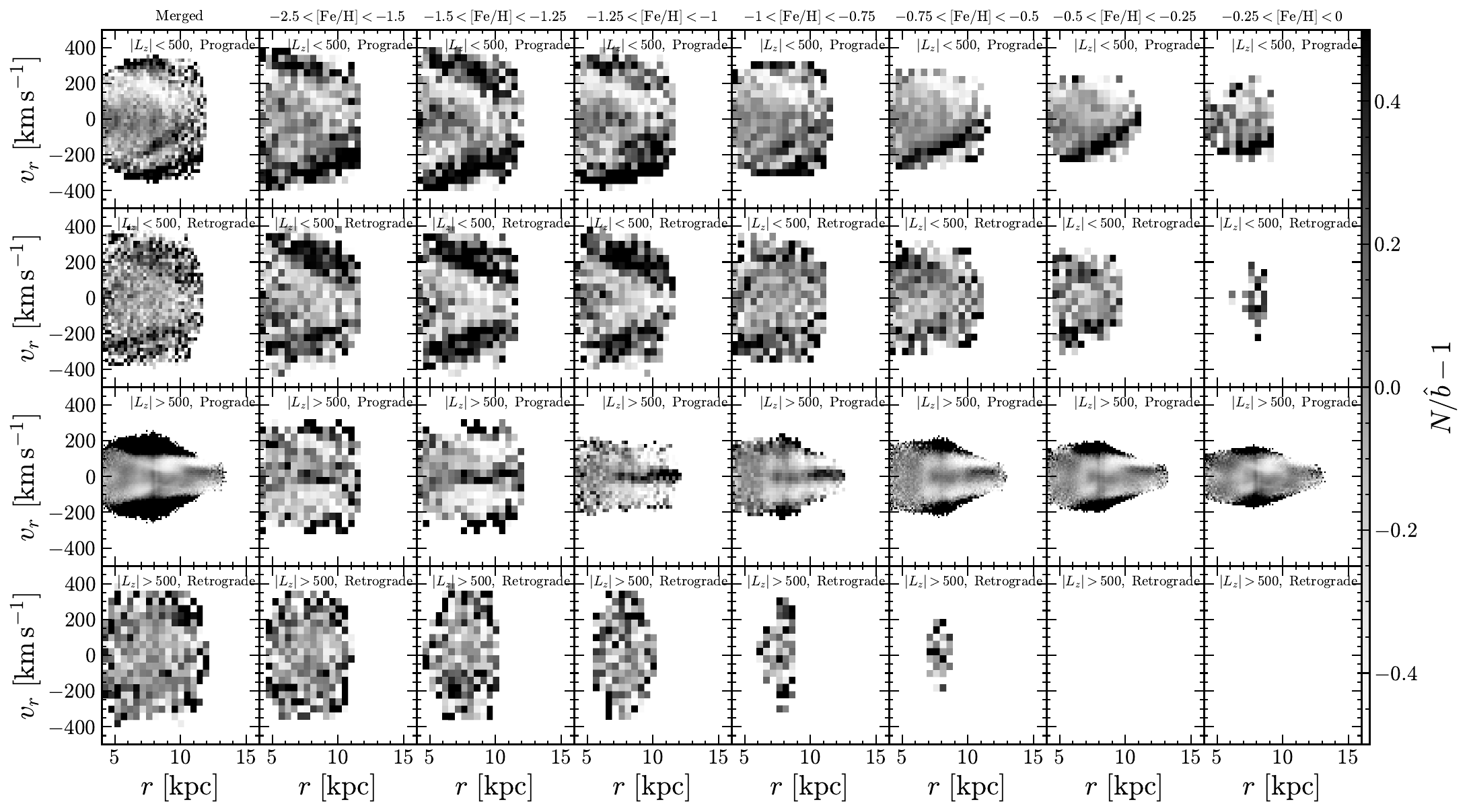}
    \caption{Residual density $N/\hat b-1$ of the Gaia DR3 RVS stars in $(r,v_{r})$ phase-space. From top to bottom: low ($|L_{z}|<500$~\kpc~\kms) and high angular momentum, prograde and retrograde stars. From left to right: all stars and seven metallicity bins.}
    \label{fig:gaia_density}
\end{figure*}
We write the counts of a mirror pair of bins as $N_{\pm}=N(r,\pm v_{r})$. The local asymmetry is
\begin{equation}
    f_{\mathrm{anti}}(r,v_{r})=\frac{N(r,{v_{r}})-N(r,{-v_{r}})}{N(r,{v_{r}})+N(r,{-v_{r}})},
\label{eq:fanti}
\end{equation}
which we show where $N_{+}+N_{-}\geq20$. \citet{Donlon_2020} developed a numerical metric for a histogram as follows:
\begin{equation}
C=\frac{\sum_{i=2}^n\left(N_i-N_{i-1}\right)^2}{\sum_{i=2}^n\left(N_i+N_{i-1}\right)^2}.
\end{equation}
The term ``causticality'', denoted as $C$, refers to a specific characteristic of a histogram. By comparing the evolution of causticality in relation to the Galactocentric radius with observed values in the VOD region, researchers have estimated that the VRM occurred approximately 3 Gyr ago. However, this one-dimensional approach to causticality is limited. It can only identify turning points or caustics within chevron structures and cannot effectively trace the entire chevrons in the $r-v_{r}$ two-dimensional space. To address this limitation, \citet{Donlon_2024} introduced the concept of two-dimensional causticality, defined as:
\begin{equation}
C=\frac{\sum(N(r,v_{r})-N(r,-v_{r}))^{2}}{\sum(N(r,v_{r})+N(r,-v_{r}))^{2}}=\frac{\sum(N_{+}-N_{-})^{2}}{\sum(N_{+}+N_{-})^{2}}.
\end{equation}

For a smooth background $b$ plus a chevron signal $s_{\pm}$, its denominator is dominated by $4b^{2}$, so $C\sim(s/b)^{2}$ measures the contrast of the chevrons rather than their asymmetry. Subtracting $b$ from the denominator instead makes the ratio unbounded for antisymmetric patterns and sensitive to Poisson noise in sparse samples. We therefore define a bounded, noise-debiased causticality.

We estimate the background $\hat b$ from the folded map $\frac{1}{2}(N_{+}+N_{-})$ only, so that it is exactly symmetric in $v_{r}$ and $N_{+}-N_{-}$ does not depend on it. At each bin, $\ln\hat b$ is the constant term of a local quadratic in $(r,v_{r})$, fitted by Poisson maximum likelihood within a Gaussian window of $\sigma_{r}=0.48$~\kpc\ and $\sigma_{v}=320$~\kms\ \citep{Loader_1999}. This form is exact for a Gaussian velocity distribution whose amplitude varies exponentially with $r$, so it follows the radial gradient of the local sample without column normalization and, unlike a Gaussian smoothing kernel, leaves no spurious residual at the peak or in the wings. We use pairs with $|v_{r}|<2.5\,\sigma_{v_{r}}(r)$ and at least three expected stars per bin, and apply the same settings to all simulations.

\begin{figure*}[t]
    \centering
    \includegraphics[width=\textwidth]{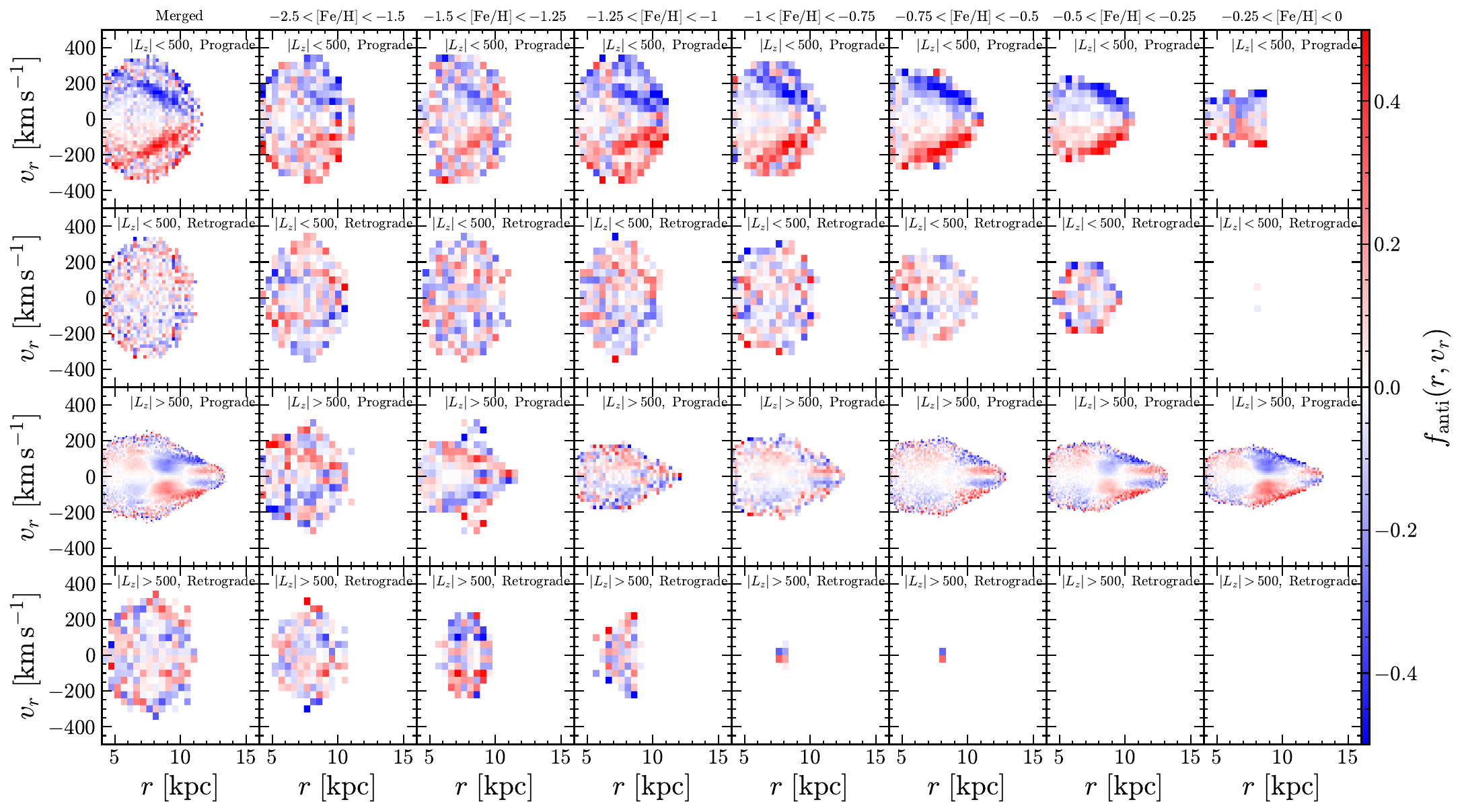}
    \caption{As Figure~\ref{fig:gaia_density}, but for the asymmetry $f_{\rm anti}$ (Equation~\ref{eq:fanti}). Pixels with fewer than 20 stars are blank.}
    \label{fig:gaia_fanti}
\end{figure*}

\begin{figure}[t]
    \centering
    \includegraphics[width=\columnwidth]{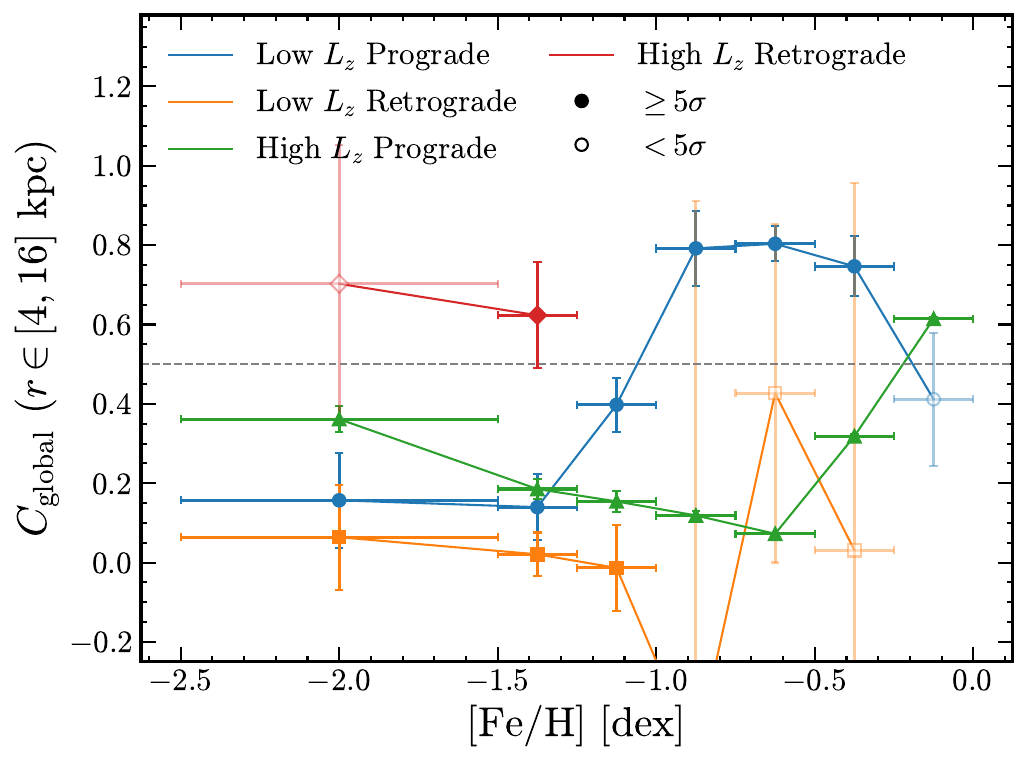}
    \caption{Global causticality $C$ versus metallicity. Filled symbols: $S\geq5$; open symbols: $S<5$. The dashed line marks $C=0.5$.}
    \label{fig:Cfeh}
\end{figure}

With $\delta_{\pm}=N_{\pm}-\hat b$, the odd and even residuals are $\delta_{O}=\frac{1}{2}(N_{+}-N_{-})$ and $\delta_{E}=\frac{1}{2}(\delta_{+}+\delta_{-})$. Subtracting the Poisson noise of each, $\frac{1}{4}(\sigma_{+}^{2}+\sigma_{-}^{2})$, we define the odd and even powers
\begin{equation}
P_{\rm odd,\,even}=\sum_{\rm pairs}\frac{\delta_{O,E}^{2}-\frac{1}{4}(\sigma_{+}^{2}+\sigma_{-}^{2})}{\bar\sigma^{2}},
\label{eq:powers}
\end{equation}
where $\sigma_{\pm}^{2}$ is the variance of each bin ($N_{\pm}$ for unit weights) and the expected variance $\bar\sigma^{2}\propto\hat b$ weights each pair by its noise. The causticality is
\begin{equation}
C=\frac{P_{\rm odd}}{P_{\rm odd}+P_{\rm even}}.
\label{eq:C}
\end{equation}
The debiased $C$ can scatter outside $[0,1]$ when the chevron power is weak. The background affects only $P_{\rm even}$, and any difference between $N_{+}$ and $N_{-}$ contributes to $P_{\rm odd}$.

We propagate the Poisson noise to $C$ with the delta method, which reproduces the scatter of $C$ in mock samples. Chevrons are detected when the total power $\frac{1}{2}(P_{\rm odd}+P_{\rm even})$ exceeds its pure-noise standard deviation by a factor $S\geq5$. The global $C$ of a selection sums both powers over $4~{\kpc}<r<16$~\kpc. We also calculate $C$ in different radial bins, and the radial variation is shown in Appendix~\ref{app:Cr}.

\subsection{Chevrons in number density and asymmetry}
\label{sec:observed}

In the residual density (Figure~\ref{fig:gaia_density}), metal-poor (${\feh}<-1$) low angular momentum stars show prominent chevrons, slightly asymmetric for prograde, while symmetric for retrograde. Metal-rich prograde stars ($-1<{\feh}<-0.25$) exhibit significant asymmetric chevrons, with a turning point at $r\approx11$~\kpc. Their $f_{\rm anti}$ maps are shown in Figure~\ref{fig:gaia_fanti}, with a pattern that appears from ${\feh}\approx-1.25$ upward, whereas the retrograde $f_{\rm anti}$ maps show no coherent signals. Additionally, asymmetric signals for high angular momentum stars only exist for the prograde case, although they are not chevron-like structures.

Figure~\ref{fig:Cfeh} presents the global causticality calculated in different metallicity bins. For ${\feh}<-1.25$, both prograde and retrograde chevrons are nearly symmetric ($C\lesssim0.16$). The prograde $C$ rises to $0.40\pm0.07$ for $-1.25<{\feh}<-1$ and to $0.75$--$0.80$ for $-1<{\feh}<-0.25$, at all radii where it is detected (Appendix~\ref{app:Cr}). The metal-rich retrograde stars show no significant chevron power ($S<2$). The global causticality of the low angular momentum stars, with all metallicity bins merged, is $C=0.54\pm0.02$ for prograde stars and $0.10\pm0.08$ for retrograde stars. 

The observed chevrons therefore come in two kinds: symmetric chevrons of metal-poor stars of either sense of rotation, and asymmetric chevrons of metal-rich prograde stars. In the rest of the paper we address which mechanism corresponds to each kind.

\section{Chevrons from Mergers}
\label{sec:mergers}

This section presents the chevrons formed by a single GSE-like merger and by multiple mergers in N-body simulations. The host galaxies and their satellites are all modeled as disky galaxies. To isolate the effects of the mergers from those of a galactic bar, the Toomre parameter of the stellar particles \citep[$Q=\sigma_{R}\kappa/3.36G\Sigma$,][]{Toomre_1964} is greater than 1 for all host galaxies and satellites, and no bar forms during the simulations, either internally or triggered by the mergers. Section~\ref{sec:single_merger} discusses a single GSE-like merger, Section~\ref{sec:double_merger} combines an ancient GSE-like merger with a recent VRM-like merger, and Section~\ref{sec:merger_obs} compares the prograde and retrograde chevrons of both runs with the observations.

\subsection{Chevrons formed by a single merger}
\label{sec:single_merger}

\begin{table}[t]
\begin{center}
\caption{Structural parameters of the host galaxy and satellites in the merger simulations.}
\label{tab:merger}
\begin{tabular}{llc}
\toprule
Component & Parameter & Value \\
\midrule
MW disk & Mass ($10^{9}~M_{\odot}$) & 15\\
(quasi-isothermal) & Scale height (\kpc) & 0.2\\
 & Scale radius (\kpc) & 2.0\\
 & Particles ($10^6$) & 1.5\\
\midrule
MW stellar halo & Mass ($10^{9}~M_{\odot}$) & 5.0\\
(double power law) & Scale radius (\kpc) & 25\\
 & Outer cut-off (\kpc) & 40\\
 & Particles ($10^6$) & 0.5\\
\midrule
MW DM halo & Mass ($10^{11}~M_{\odot}$) & 5.0\\
(NFW) & Scale radius (\kpc) & 15\\
 & Outer cut-off (\kpc) & 120\\
 & Particles ($10^6$) & 4.0\\
\midrule
Satellite disk & Mass ($10^{9}~M_{\odot}$) & 0.5\\
(quasi-isothermal) & Scale height (\kpc) & 1.5\\
 & Scale radius (\kpc) & 2.5\\
 & Particles ($10^6$) & 0.5\\
\midrule
Satellite DM halo & Mass ($10^{11}~M_{\odot}$) & 2.0\\
(NFW) & Scale radius (\kpc) & 12\\
 & Outer cut-off (\kpc) & 60\\
 & Particles ($10^6$) & 2.0\\
\bottomrule
\end{tabular}
\end{center}
\end{table}

We use \texttt{Gadget4} \citep{Springel_2021} for the N-body simulations, with initial conditions for the host galaxies and satellites generated with the {\tt python} package \texttt{Agama} \citep{Vasiliev_2018}. The host galaxy consists of a quasi-isothermal stellar disk, a double power-law stellar halo and an NFW \citep{Navarro_1997} dark matter (DM) halo, and each satellite of a quasi-isothermal stellar disk and an NFW DM halo. The parameters of these initial conditions closely follow those of \citet{Naidu_2021} and are summarized in Table~\ref{tab:merger}.

The stellar halo allows us to investigate chevrons that the mergers may induce in in-situ halo stars. To enhance such signals and to give all stellar particles of the host the same mass, we increase the mass of the stellar halo to about five times the most recent observational estimates \citep{Deason_2019, Mackereth_2020}.

The orbit of the satellite is also taken from \citet{Naidu_2021}, with three modifications: (1) the orbital plane is the mid-plane of the host galaxy; (2) the satellite is placed at the virial radius of the host galaxy, with the kinetic energy of a point mass of the same mass on a circular orbit; (3) the orbit is prograde, with circularity $L/L_{c}=0.5$, where $L_{c}$ is the angular momentum of the circular orbit with the same energy. The simulation runs from a lookback time of $t_{\rm lb}=10$~Gyr to the present, and the collision occurs at $t_{\rm lb}\approx8.5$~Gyr.

The remnant of a radial merger is elongated in configuration space, so the chevrons that we see would depend on the solar position. However, without a bar, the simulated galaxies offer no physical way to place the correct solar position. We therefore use all stellar particles in $4~{\kpc}<r<16$~{\kpc} here and for the evolution of the asymmetry in Section~\ref{sec:evolution}, without a selection function.

\begin{figure*}[t]
    \centering
    \includegraphics[width=\textwidth]{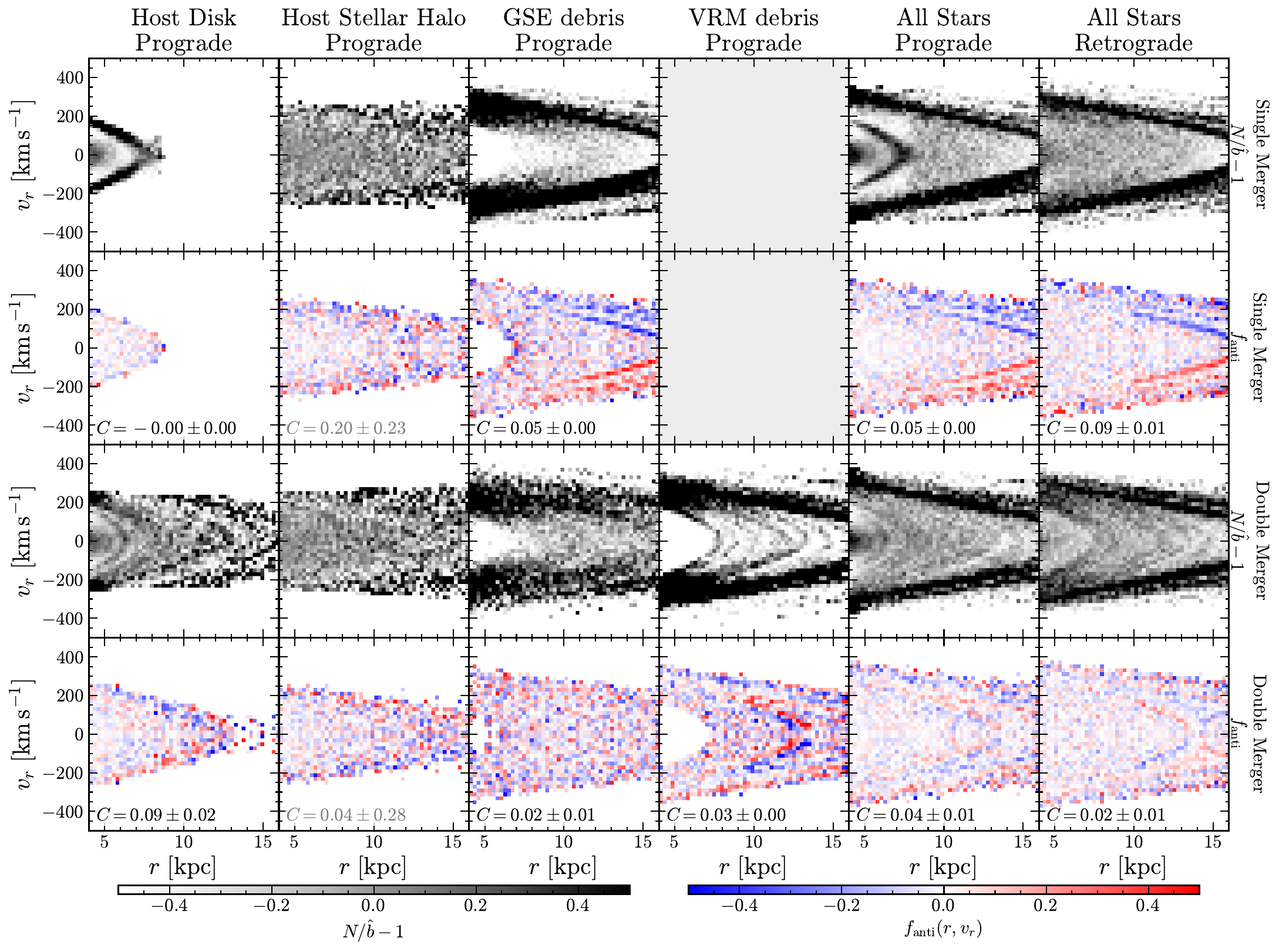}
    \caption{Present-day low angular momentum ($|L_{z}|<500$~\kpc~\kms) stellar particles of the single-merger (top two rows) and double-merger (bottom two rows) runs, using all particles in $4~{\kpc}<r<16$~\kpc\ without a selection function. For each run, the upper row shows the residual density $N/\hat b-1$ and the lower row $f_{\rm anti}$, with the global $C$ of each panel (gray: $S<5$). Columns: prograde particles of the host disk, the host stellar halo, the GSE debris and the VRM debris, and all stellar particles combined, prograde and retrograde. Bins and color scales are as in Figures~\ref{fig:gaia_density} and \ref{fig:gaia_fanti}.}
    \label{fig:merger_today}
\end{figure*}

We examine the merger debris as well as the in-situ stellar disk and halo. Because the fraction of retrograde stars in a typical disk is small, Figure~\ref{fig:merger_today} shows the individual components for prograde particles with low angular momentum ($0<L_{z}<500$~\kpc~\kms), together with all stellar particles combined for both senses of rotation.

The merger heats the disk. Its low angular momentum prograde particles, confined to $r\lesssim9$~\kpc, form one sharp radial chevron that is symmetric about $v_{r}=0$ ($C=0.00\pm0.00$) and persists for $\sim8.5$~Gyr after the collision.

The stellar halo has a smooth distribution in the radial phase-space, without significant chevron power at the present day ($S=3.6$). Kinematically hot stars phase-mix faster, so their chevrons are smoothed out by phase mixing and dynamical friction. We discuss the evolution of the asymmetries in the radial phase-space in Section~\ref{sec:evolution}.

The debris of the merger forms distinct chevrons, as discussed in several previous studies \citep[e.g.][]{Quinn_1984, Belokurov_2022, Davies_2022, Davies_2023, Donlon_2024}. These chevrons are most prominent in the outer galaxy, where there has not been enough time for mixing, but some are also visible in the inner region, $4~{\kpc}<r<16$~\kpc. Their turning point lies at a Galactocentric radius of $r\approx20$~\kpc, about twice the observed value. Their $f_{\rm anti}$ shows thin asymmetric chevrons, but the debris is globally symmetric ($C=0.05\pm0.00$).

\subsection{Chevrons formed by multiple mergers}
\label{sec:double_merger}

To mimic multiple mergers, we add a second GSE-like satellite at $t_{\rm lb}=3$~Gyr to the simulation of Section~\ref{sec:single_merger}, as the progenitor of the VRM \citep[e.g.][]{Donlon_2020, Donlon_2023, Donlon_2024}; it collides with the host at $t_{\rm lb}\approx2.5$~Gyr. Its properties are listed in Table~\ref{tab:merger}, and its orbit is the same as that of the first satellite.

The second merger heats the disk again and produces more splashed disk stars than the single merger. Its low angular momentum prograde particles now reach $r\approx14$~\kpc\ and form several distinct chevrons, with $C=0.09\pm0.02$. As in the single-merger run, the stellar halo has a smooth distribution in the radial phase-space ($S=3.4$). The chevrons of the ancient GSE-like merger are noticeably smoother than in the single-merger run ($C=0.02\pm0.01$), probably because of the additional recent merger \citep{Davies_2022, Donlon_2024}, which accelerates the phase mixing of the first merger's debris.

In contrast, the debris of the recent VRM-like merger shows distinct, nested chevrons in the radial phase-space. Chevrons of a recent merger have positive caustic velocities \citep{Donlon_2024}. Their $f_{\rm anti}$ shows narrow asymmetric streams, but 2.5~Gyr after the collision the VRM debris is already globally symmetric ($C=0.03\pm0.00$).

\subsection{Prograde and retrograde chevrons}
\label{sec:merger_obs}

Mergers make the chevrons of the stellar disk and of the debris strongly asymmetric shortly after each collision, but the retrograde particles show comparable features in the radial phase-space. The global causticality of all stars rises and decays together for prograde and retrograde particles after each collision, which can be found in Figure~\ref{fig:C_evolution}. At the present day, all stars have $C=0.05\pm0.01$ (prograde) and $0.09\pm0.01$ (retrograde) in the single-merger run, and $0.04\pm0.01$ and $0.02\pm0.01$ in the double-merger run. Mergers thus produce chevrons, and transient asymmetries, in prograde and retrograde stars, whereas the observed asymmetry is confined to prograde stars.

\section{Chevrons from Bar Resonances}
\label{sec:bar}

Stars with the same energy move along similar trajectories in phase-space, and the corresponding surfaces of section appear as chevron-like structures in the radial phase-space. A galactic bar transfers angular momentum and energy between stars in the inner and outer regions of the Milky Way. During this process, some stars are trapped on resonant orbits with similar energies, which produces chevron-like overdensities in the radial phase-space.

One of the key motivations for linking the radial chevrons to bar resonances is the correspondence between the horizontal ridge in energy--angular momentum ($E-L_{z}$) space and one of the chevrons reported by \citet{Belokurov_2022} \citep{Dillamore_2023}. \citet{Dillamore_2024} examined the chevrons predicted by a decelerating bar in considerable detail with an analytical model and test-particle simulations. In Section~\ref{sec:theory}, we summarize the resonant dynamics of a decelerating bar. In Section~\ref{sec:testparticle}, we separate the components of their test-particle simulations, add a warm disk, and vary the history of the bar. Section~\ref{sec:nbody} examines whether such chevrons form in self-consistent N-body simulations.

\subsection{Resonant trapping by a decelerating bar}
\label{sec:theory}

We summarize the resonant dynamics of a decelerating bar, and how it differs from a steadily rotating bar, following \citet{Chiba_2021} and \citet{Dillamore_2024}. The motion is confined to the plane, and the bar is a rigidly rotating $m=2$ quadrupole, without flexing or winding, added as a small perturbation to an axisymmetric potential $\Phi_{0}$, for which \citet{Dillamore_2024} use the isochrone potential \citep{Henon_1959, Eggen_1962}, in which all orbits are analytic \citep{Binney_2008}:
\begin{equation}
\begin{aligned}
    \Phi(R,\varphi,t)=&\,\Phi_{0}(R)\\
    &-\frac{A\,R^{2}}{(R_{\rm b}+R)^{5}}\cos\left[2\left(\varphi-\int_{0}^{t}\Omega_{\rm p}\,{\rm d}t'\right)\right],
\end{aligned}
    \label{eq:barpotential}
\end{equation}
where $R_{\rm b}$ is the scale length of the bar, $A>0$ its amplitude and $\Omega_{\rm p}$ its pattern speed.

In the action--angle variables $(J_{R},J_{\varphi})$ and $(\theta_{R},\theta_{\varphi})$ of $\Phi_{0}$, an orbit is resonant when its radial and azimuthal frequencies satisfy
\begin{equation}
    m\left(\Omega_{\varphi}-\Omega_{\rm p}(t)\right)+l\,\Omega_{R}=0,
    \label{eq:resonance}
\end{equation}
for integers $l$ and $m$. Many N-body simulations indicate that the deceleration rate $-\dot\Omega_{\mathrm{p}}$ decreases with time \citep[e.g.][]{Aumer_2015}. The slowing rate of the bar can be better described by a dimensionless parameter:
\begin{equation}
    \eta\equiv\frac{v_{\text{CR}}}{v_{\text{c}}}=-\frac{\dot\Omega_{\text{p}}}{\Omega_{\text{p}}^2}=\text{Const},
    \label{eq8: Slowing Rate}
\end{equation}
where $v_{\text{CR}}$ is the velocity of the corotation radius of the bar and $v_{\text{c}}$ is the circular velocity. As $\Omega_{\rm p}$ decreases, each resonance moves outward to larger actions and sweeps through the phase-space \citep{Chiba_2021}.

Near a resonance, we can define the slow angle
\begin{equation}
    \theta_{\rm s}=l\,\theta_{R}+m\left(\theta_{\varphi}-\int_{0}^{t}\Omega_{\rm p}(t')\,{\rm d}t'\right),
    \label{eq:slowangle}
\end{equation}
and the corresponding frequency:
\begin{equation}
    \Omega_{\text{s}}\equiv\dot\theta_{\text{s}}=l \Omega_{R}+m\left(\Omega_\varphi-\Omega_{\mathrm{p}}(t)\right)=0. 
    \label{eq10: Slow Frequency}
\end{equation}
Similarly we also have a fast angle variable $\theta_{\text{f}}=\theta_{\text{R}}$. The generating function $W=[l\,\theta_{R}+m(\theta_{\varphi}-\int_{0}^{t}\Omega_{\rm p}\,{\rm d}t')]J_{\rm s}+\theta_{R}J_{\rm f}$ defines the slow and fast actions, with $J_{R}=lJ_{\rm s}+J_{\rm f}$ and $J_{\varphi}=mJ_{\rm s}$, and adds $\partial W/\partial t=-m\Omega_{\rm p}J_{\rm s}$ to the Hamiltonian. Averaging over $\theta_{R}$ keeps only the terms of the bar potential that depend on $\theta_{\rm s}$, of which the lowest harmonic dominates near the resonance:
\begin{equation}
    \bar H=H_{0}(\boldsymbol{J})+\Psi(\boldsymbol{J})\cos\theta-m\,\Omega_{\rm p}(t)\,J_{\rm s},
    \label{eq:averaged}
\end{equation}
where $\theta\equiv\theta_{\rm s}+\psi$, and $\Psi$ and $\psi$ are the amplitude and phase of this harmonic of $\Phi_{\rm bar}$ averaged along the unperturbed orbit. 

Hamilton's equations give $\dot J_{\rm s}=\Psi\sin\theta$ and $\dot\theta=\partial H_{0}/\partial J_{\rm s}-m\Omega_{\rm p}+(\partial\Psi/\partial J_{\rm s})\cos\theta$. Differentiating $\dot\theta$, and neglecting the growth of the bar and terms of second order in $\Psi$, gives $\ddot\theta=G\Psi\sin\theta-m\dot\Omega_{\rm p}$, where $G\equiv\partial^{2}H_{0}/\partial J_{\rm s}^{2}$ is the `cooperation parameter' \citep{Earn_1996} or `inertial response' \citep{Collett_1997}. With the origin of $\theta$ at the stable equilibrium of a steady bar (shifting $\theta$ by $\pi$ if $G>0$), $\omega^{2}\equiv|G\Psi|$ and Equation~(\ref{eq8: Slowing Rate}), this is the pendulum equation \citep{Chirikov_1979} with a constant torque:
\begin{equation}
    \ddot\theta=-\omega^{2}\left(\sin\theta-\lambda\right),\qquad\lambda\equiv\frac{m\,\eta\,\Omega_{\rm p}^{2}}{\omega^{2}}.
    \label{eq:pendulum}
\end{equation}
Its first integral is the pendulum energy
\begin{equation}
    E_{\rm p}=\frac{1}{2}\dot\theta^{2}-\omega^{2}\left(\cos\theta+\lambda\,\theta\right),
    \label{eq:pendulumenergy}
\end{equation}
whose second term is the effective potential (Figure~4 of \citealt{Chiba_2021}). For $\lambda<1$, it has a minimum at $\theta=\arcsin\lambda$, the center of the resonance, and a local maximum at the escape angle $\theta=\pi-\arcsin\lambda$. Stars with $E_{\rm p}$ below this maximum librate about the center, are trapped and are carried outward with the resonance as the bar slows. Stars above it circulate and escape. The deceleration tilts the effective potential, so the trapped region shrinks as $\lambda$ grows and vanishes for $\lambda\geq1$. A steadily rotating bar ($\lambda=0$) traps stars in an island symmetric about $\theta=0$, with no preferred sign of $v_{r}$. A decelerating bar centers the island on $\theta=\arcsin\lambda>0$, so trapped stars seen at a fixed position relative to the bar preferentially have one sign of $v_{r}$, which produces an asymmetric chevron \citep{Dillamore_2024}.

As illustrated in \citet{Chiba_2021} and \citet{Dillamore_2024}, the solution between $0$ and $\pi/2$ corresponds to particles with lower $J_{\text{s}}$ or {\lz} while the solution between $\pi/2$ and $\pi$ is associated with particles with higher {\lz} for prograde stars. As a result, the resonant orbits with prograde azimuthal rotation for each resonant mode $l/m$ have two populations: low {\lz} and high {\lz}. The second solution is exactly the escape angle in \citet{Chiba_2021}, at which the effective potential has a local maximum. This local maximum of the effective potential defines an escape energy. Particles with energy larger than the escape energy would escape the resonance of the bar. An important point to note is that if the pattern speed of the bar experiences a rapid decrease, specifically when $\lambda\geq1$ (Equation~\ref{eq:pendulum}), it is anticipated that no particles will become trapped in the resonant orbits due to the action of the decelerating bar. 

In contrast, the retrograde resonant orbits have only one population. The difference in the populations of prograde and retrograde resonant orbits can be understood through the orbit families in a rotating barred potential: the $x_{1}, x_{2}, x_{3}$, and $x_{4}$ orbits. The ``parent'' orbits for prograde resonant orbits include the $x_{1}, x_{2},$ and $x_{3}$ orbits. The $x_{1}$ orbits are aligned with the major axis of the bar, while the $x_{2}$ and $x_{3}$ orbits are aligned with the minor axis, which results in two distinct populations of resonant orbits. In contrast, the ``parent'' orbit for retrograde resonant orbits is the $x_{4}$ orbit, which is parallel to the minor axis of the bar. This configuration leads to only one population of resonant orbits for retrograde particles.

\subsection{Test-particle simulations}
\label{sec:testparticle}

\begin{table}[t]
\begin{center}
\caption{Bar models used in the test-particle simulations.}
\label{tab:bars}
\begin{tabular}{lcccl}
\toprule
Model & $\Omega_{\rm i}$ & $\Omega_{\rm f}$ & $\eta$ & Notes \\
 & \multicolumn{2}{c}{(\kmskpc)} & & \\
\midrule
B1 & $-80$ & $-35$ & 0.003 & fiducial\\
B2 & $-80$ & $-35$ & 0.004 & steady after 6.6~Gyr\\
B3 & $-35$ & $-35$ & 0 & steady\\
B4 & $-35$ & $-22$ & 0.003 & slow start\\
B5 & $-80$ & $-16$ & 0.009 & rapid deceleration\\
\bottomrule
\end{tabular}
\end{center}
\end{table}

\begin{figure}[t]
    \centering
    \includegraphics[width=\columnwidth]{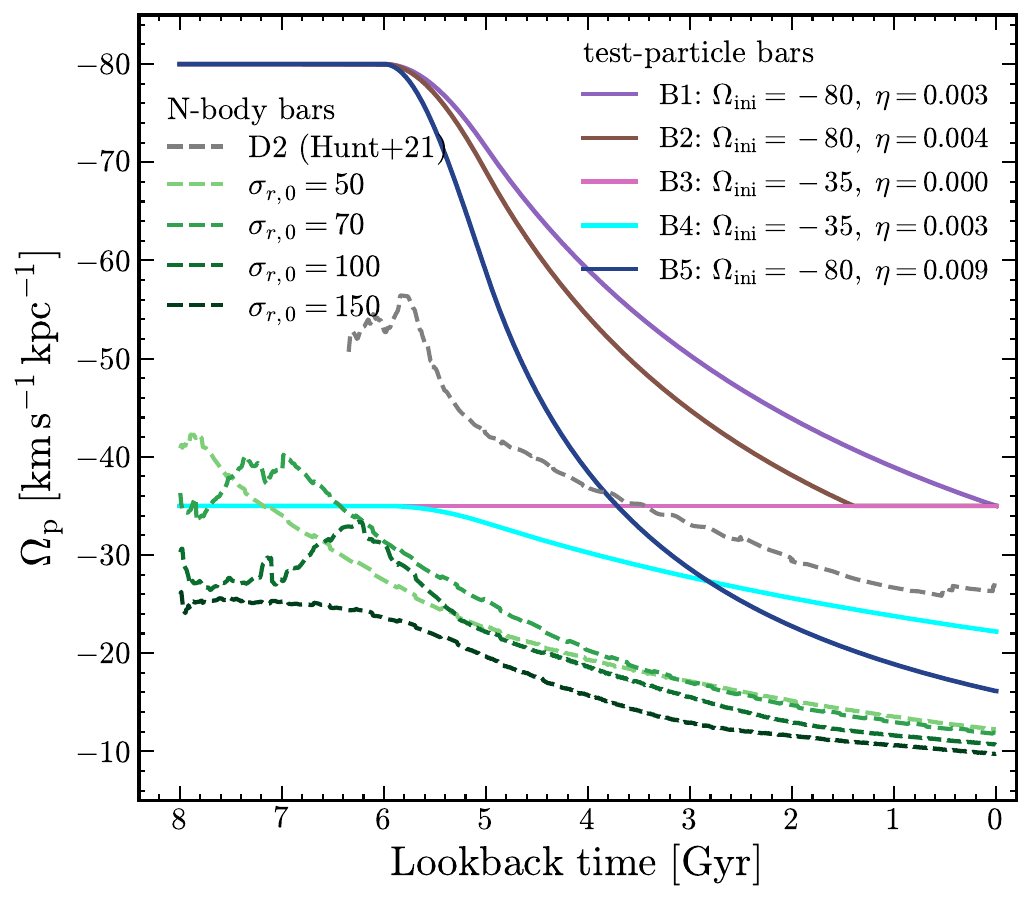}
    \caption{Pattern speed evolution of the bar models. Solid lines: the test-particle bars B1--B5 (Table~\ref{tab:bars}). Dashed lines: the bars that form in the isolated N-body models with $\sigma_{r,0}=50$, 70, 100 and 150~\kms\ (light to dark green) and in the D2 model of \citet{Hunt_2021} (gray).}
    \label{fig:patternspeed}
\end{figure}

\citet{Dillamore_2024} reproduced chevrons similar to those predicted by the analytical calculation with test-particle simulations in a Milky Way potential with a decelerating bar, for a flattened rotating component and a stellar halo. The flattened rotating component is intended to mimic the hot thick disk \citep{Dillamore_2024}, but its distribution function closely resembles a spheroidal halo, so that the two components are in effect stellar halos with slightly different distribution functions. Their combined result also has the two components in a ratio of nearly 1:1, which makes it difficult to determine which one is responsible for the chevrons in their simulations.

We therefore follow the two components of \citet{Dillamore_2024} separately and add a typical disk component for comparison. We integrate the test particles in the Milky Way potential of \citet{Sormani_2022}, fitted to the model of \citet{Portail_2016}. A sudden onset of the bar is unphysical, so the bar grows slowly, following the adiabatic growth model of \citet{Dehnen_2000},
\begin{equation}
    A(t)=A_{\mathrm{f}}\left(\frac{3}{16} \xi^5-\frac{5}{8} \xi^3+\frac{15}{16} \xi+\frac{1}{2}\right),\quad \xi=\frac{2t}{t_{1}}-1,
    \label{eq:growth}
\end{equation}
where $A_{\text{f}}$ is the final bar strength and $t_{1}=2$~Gyr. The pattern speed is constant during the growth of the bar. With the deceleration rate $\eta$, the pattern speed then evolves as
{\small
\begin{equation}
    \Omega_{\mathrm{p}}(t)= \begin{cases}\Omega_{\mathrm{i}} & t<t_1, \\ \Omega_{\mathrm{i}}\left[1+\frac{1}{2} \eta \Omega_{\mathrm{i}}\left(t-t_1\right)^2 /\left(t_2-t_1\right)\right]^{-1} & t_1 \leq t<t_2, \\ \Omega_2\left[1+\eta \Omega_2\left(t-t_2\right)\right]^{-1} & t \geq t_2,\end{cases}
    \label{eq:patternspeed}
\end{equation}
}
where $\Omega_{\mathrm{i}}$ is the initial pattern speed, $t_{2}=3$~Gyr and $\Omega_2 \equiv \Omega_{\mathrm{i}}[1+\frac{1}{2} \eta \Omega_{\mathrm{i}}(t_2-t_1)]^{-1}$. Negative pattern speeds denote clockwise rotation in our frame.

We consider five bar models (Table~\ref{tab:bars} and Figure~\ref{fig:patternspeed}). The fiducial bar B1 forms with $\Omega_{\rm i}=-80$~\kmskpc\ and decelerates slowly, with $\eta=0.003$, to $-35$~\kmskpc\ at the final snapshot, $t=8$~Gyr \citep[e.g.][]{Dillamore_2024, Zhang_2025}. B2 decelerates more rapidly ($\eta=0.004$), reaches $-35$~\kmskpc\ at $t=6.6$~Gyr, similar to \citet{Dillamore_2024}, and then rotates steadily until the final snapshot. B3 rotates steadily at $\Omega_{\rm p}=-35$~\kmskpc, to explore the resonances of a bar with a constant pattern speed. B4 and B5 separate the roles of the initial pattern speed and of the deceleration rate (Section~\ref{sec:nbody}): B4 decelerates slowly from a low initial pattern speed ($\Omega_{\rm i}=-35$~\kmskpc), and B5 decelerates extremely rapidly ($\eta=0.009$) from $\Omega_{\rm i}=-80$~\kmskpc. As a real bar slows down, its length increases roughly with the corotation radius \citep[e.g.][]{Athanassoula_1992}, so we scale the non-axisymmetric multipoles of the bar potential in radius by $\Omega_{0}/\Omega_{\text{p}}$, where $\Omega_{0}=-39$~\kmskpc\ is the pattern speed of the model of \citet{Sormani_2022}. The mass of the bar should also increase during this process. We emulated this by scaling the amplitudes of the multipoles, but it did not significantly change our results, so we keep the amplitudes constant while the bar decelerates.

The distribution functions of the flattened rotating component and of the stellar halo follow \citet{Dillamore_2024}. The flattened rotating component is an extremely hot exponential disk \citep{Vasiliev_2018}:
\begin{equation}
\begin{aligned}
f_{\text{disk}}(\boldsymbol{J}) & \propto \tilde{J}^3 \exp \left(-\frac{\tilde{J}}{J_{\phi, 0}}\right) \exp \left(-\frac{\tilde{J} J_\text{r}}{J_{\text{r}, 0}^2}\right) \exp \left(-\frac{\tilde{J} J_z}{J_{z, 0}^2}\right) \\
& \times \begin{cases}1 & J_\phi>0, \\
\exp \left(\frac{\tilde{J} J_\phi}{J_{\text{r}, 0}^2}\right) & J_\phi<0,\end{cases} \\
\tilde{J} & \equiv\left|J_\phi\right|+J_{\mathrm{r}}+0.25 J_z,
\end{aligned}
\label{eq:flattened}
\end{equation}
with $(J_{\text{r},0},J_{z,0},J_{\phi,0})=(1100,200,400)$~\kpc~\kms. The dominant radial action gives a large fraction of highly eccentric orbits, so this distribution function describes an oblate, net-rotating halo-like component rather than a disk. We regard it as an analog of the heated in-situ and kinematically halo-like component, but on net prograde orbits. The stellar halo has an isotropic quasi-spherical distribution function \citep{Jeffreson_2017, Vasiliev_2018} with a double power-law density profile,
\begin{equation}
    \rho_{\text{halo}}\propto\left(\frac{r}{r_{\mathrm{s}}}\right)^{-\gamma}\left(1+\frac{r}{r_{\mathrm{s}}}\right)^{\gamma-\beta},
\label{eq:doublepowerlaw}
\end{equation}
with inner and outer slopes $\gamma=2.3$ and $\beta=4.6$ \citep{Deason_2011} and break radius $r_{\text{s}}=25$~\kpc\ \citep{Watkins_2009, Deason_2011, Faccioli_2014, Pila_2015}. The warm disk has a quasi-isothermal distribution function \citep{Vasiliev_2018}, with scale radius $R_{\text{disk}}=2.5$~\kpc, scale height $h_{\text{disk}}=0.25$~\kpc\ and central radial velocity dispersion $\sigma_{r,0}=100$~\kms. The initial conditions of all components are generated in the initial axisymmetric potential.

\begin{figure*}[t]
    \centering
    \includegraphics[width=\textwidth]{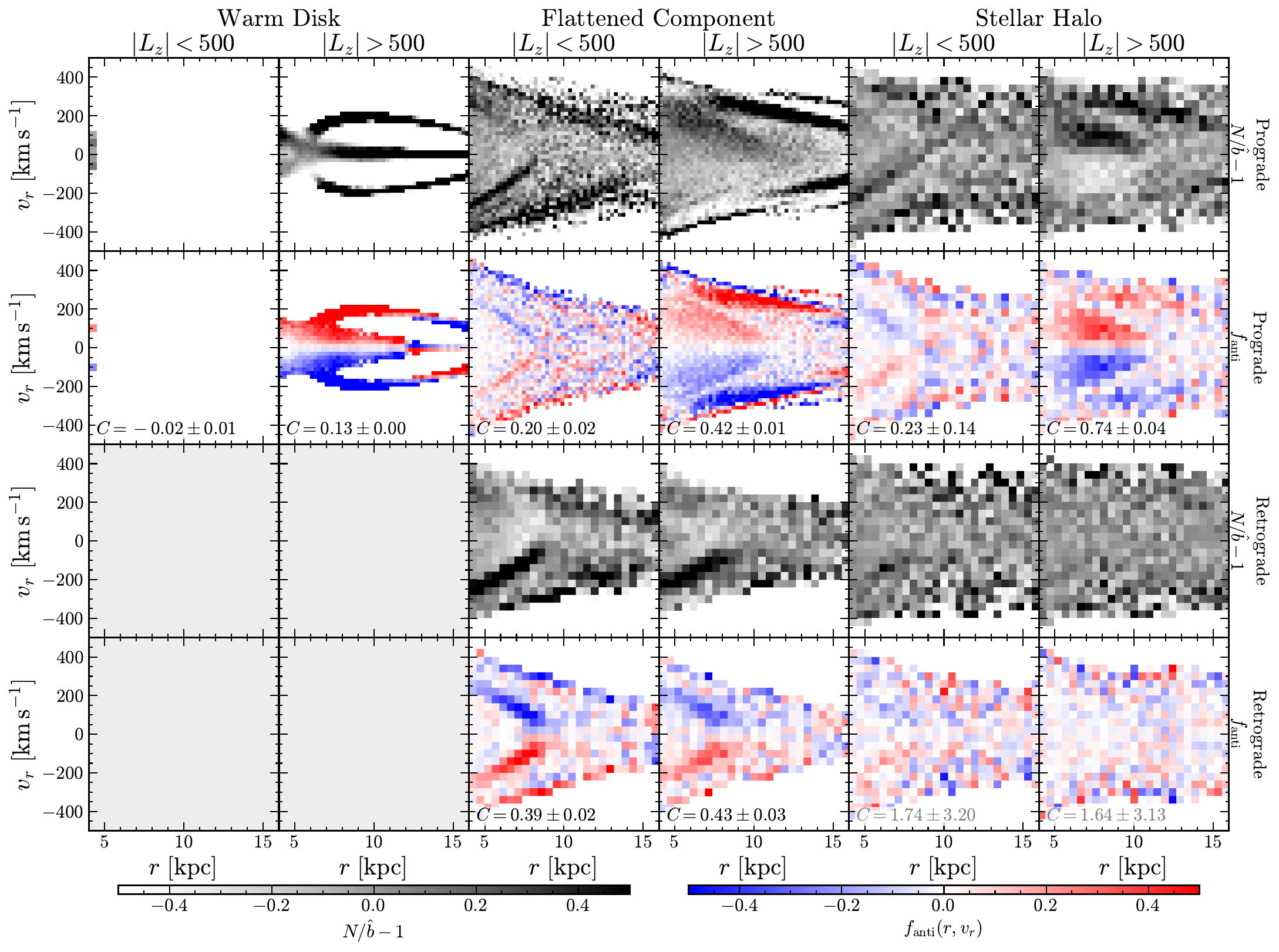}
    \caption{Final snapshot of test particles using the fiducial bar model B1 in $4~{\kpc}<r<16$~\kpc, weighted by the selection function (Equation~\ref{eq:selection}). Columns: the warm disk, the flattened rotating component and the stellar halo, each with low ($|L_{z}|<500$~\kpc~\kms) and high ($|L_{z}|>500$~\kpc~\kms) angular momentum. Rows: the residual density $N/\hat b-1$ and $f_{\rm anti}$ of prograde (top two rows) and retrograde (bottom two rows) particles, with the global $C$ of each panel (gray: $S<5$). The warm disk has almost no retrograde particles (empty panels).}
    \label{fig:bar_fiducial}
\end{figure*}

To compare with the local Gaia sample, we weight each particle by a selection function of its heliocentric distance $D$ \citep{Dillamore_2024},
\begin{equation}
    S(D)\propto\exp(-D/D_{0}),
\label{eq:selection}
\end{equation}
which represents the fraction of stars at distance $D$ included in the data sample. The scale length $D_{0}=1.25$~\kpc\ is a good fit beyond 2~\kpc, as demonstrated by \citet{Dillamore_2024}. We place the Sun at $R_{0}=8.122$~\kpc\ with $\phi_{\rm bar}-\phi_{\odot}=-30^{\circ}$ \citep{Wegg_2015}. Figure~\ref{fig:bar_fiducial} shows the three components at the final snapshot ($t=8$~Gyr) for model B1. The other models are described below and their asymmetries are compared in Section~\ref{sec:evolution}. We divide the particles of each component into four populations by angular momentum: low ($|L_{z}|<500$~\kpc~\kms) and high ($|L_{z}|>500$~\kpc~\kms), prograde and retrograde.

The slowly decelerating bar B1, which keeps decelerating from its formation until the final snapshot, is the most realistic case. It produces several significant chevrons in all three components. The warm disk, which can represent either a thin or a thick disk, rotates mostly prograde and contains almost no low-$L_{z}$ particles. Its prograde particles with high angular momentum form a strongly asymmetric chevron within $4~{\kpc}<r<16$~\kpc. More particles have $v_{r}>0$ in the inner region and more have $v_{r}<0$ in the outer region, with a transition radius $r\sim12.5$~\kpc.

The flattened rotating component, an oblate halo-like structure in which a large fraction of stars move radially, forms additional chevrons in all four populations. Its prograde particles with low angular momentum form about two distinct chevrons in this radial range. Their asymmetry shows that particles between pericenter and apocenter have $v_{r}<0$, and the sign reverses near the turning point of each chevron. Particles with small radial actions, in the central region of the phase-space, form no noticeable chevrons and remain smooth. Prograde particles with high angular momentum behave differently, but those with small radial actions show chevrons similar to those of the warm disk.

For retrograde particles, we expect similar distributions at high and low angular momentum, because both belong to the same resonant population. The signal of high angular momentum retrograde particles is weaker because they are scarce. Retrograde particles with low angular momentum show about two significant chevrons, with asymmetries similar to those of the prograde particles. A notable signature is that both prograde and retrograde particles with low radial actions form an asymmetric chevron whose turning point lies at $r\approx8$~\kpc, close to the solar radius, although they arise from different resonance modes.

Compared with the other two components, the stellar halo is much smoother because of its random motions. Only its prograde particles show some weak asymmetric chevron-like patterns. Halo particles with high angular momentum show asymmetric chevrons similar to those of the warm disk and the flattened rotating component, while the low angular momentum ones are much weaker. However, halo stars are identified in the observations with $|L_{z}|<500$~\kpc~\kms, so chevrons formed by the bar in the stellar halo are difficult to observe.

In model B2, the pattern speed decreases to $\Omega_{\text{p}}=-35$~\kmskpc\ at $t=6.6$~Gyr, after which the bar rotates steadily for another 1.4~Gyr. This tests whether the chevrons formed by a decelerating bar are long-lived and whether a steadily rotating bar smooths them. The chevrons of B2 are nearly identical to those of B1, with the same number of chevrons and the same turning points. The steady phase smooths the chevrons formed during the deceleration, particularly in the stellar halo.

In model B3, a steadily rotating bar produces almost no chevrons in the warm disk, the flattened rotating component or the stellar halo, even though we can identify some weak resonance ridges in the energy--angular momentum plane. Only prograde particles with low angular momentum form one symmetric chevron, with its turning point at $r\gtrsim15$~\kpc.

Reducing the initial pattern speed or increasing the deceleration rate traps fewer particles on resonant orbits and gives weaker chevrons than B1. The deceleration rate has the larger effect. The rapidly decelerating bar B5 does not form significant chevrons in any component, as expected from Equation~(\ref{eq:pendulum}): for large $\eta$, $\lambda$ exceeds unity over most of the resonance and no orbits are trapped. The slow-starting bar B4 still produces some chevrons, especially in the flattened rotating component, but they are more extended in radius than those of B1, because its lower pattern speed gives a larger corotation radius and a longer bar. Prominent asymmetric prograde chevrons therefore require a bar that formed with a high initial pattern speed, so that it sweeps stars from the inner Galaxy as it slows down, and that decelerates slowly enough to trap them efficiently.

\subsection{N-body simulations}
\label{sec:nbody}

\begin{table}[t]
\begin{center}
\caption{Structural parameters of the isolated N-body galaxies.}
\label{tab:nbody}
\begin{tabular}{llc}
\toprule
Component & Parameter & Value \\
\midrule
MW disk & Mass ($10^{9}~M_{\odot}$) & 40\\
(quasi-isothermal) & Scale height (\kpc) & 0.25\\
 & Scale radius (\kpc) & 2.5\\
 & Particles ($10^6$) & 4.0\\
\midrule
MW stellar halo & Mass ($10^{9}~M_{\odot}$) & 5.0\\
(double power law) & Scale radius (\kpc) & 25\\
 & Outer cut-off (\kpc) & 40\\
 & Particles ($10^6$) & 0.5\\
\midrule
MW DM halo & Mass ($10^{11}~M_{\odot}$) & 9.6\\
(NFW) & Scale radius (\kpc) & 15\\
 & Outer cut-off (\kpc) & 206\\
 & Particles ($10^6$) & 4.0\\
\bottomrule
\end{tabular}
\end{center}
\end{table}

\begin{figure*}[t]
    \centering
    \includegraphics[width=\textwidth]{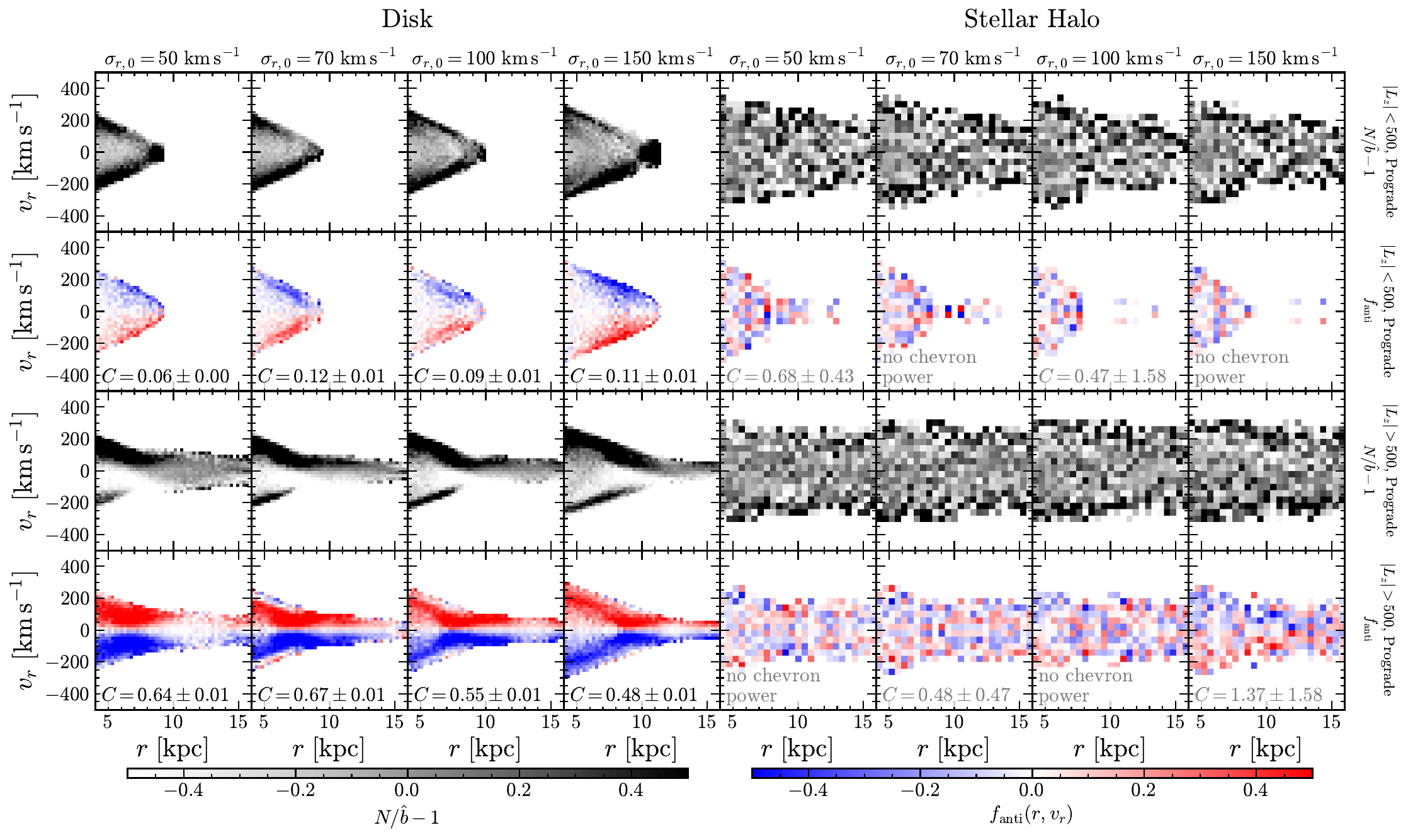}
    \caption{Present-day ($t=10$~Gyr) disk (left four columns) and stellar halo (right four columns) particles of the four isolated N-body models ($\sigma_{r,0}=50$, 70, 100 and 150~\kms) in $4~{\kpc}<r<16$~\kpc, weighted by the selection function with the solar position~2 (Figure~\ref{fig:views}). Rows: the residual density $N/\hat b-1$ and $f_{\rm anti}$ of prograde particles with low ($0<L_{z}<500$~\kpc~\kms, top two rows) and high ($L_{z}>500$~\kpc~\kms, bottom two rows) angular momentum, with the global $C$ of each panel (gray: $S<5$).}
    \label{fig:nbody}
\end{figure*}

\begin{figure}[t]
    \centering
    \includegraphics[width=\columnwidth]{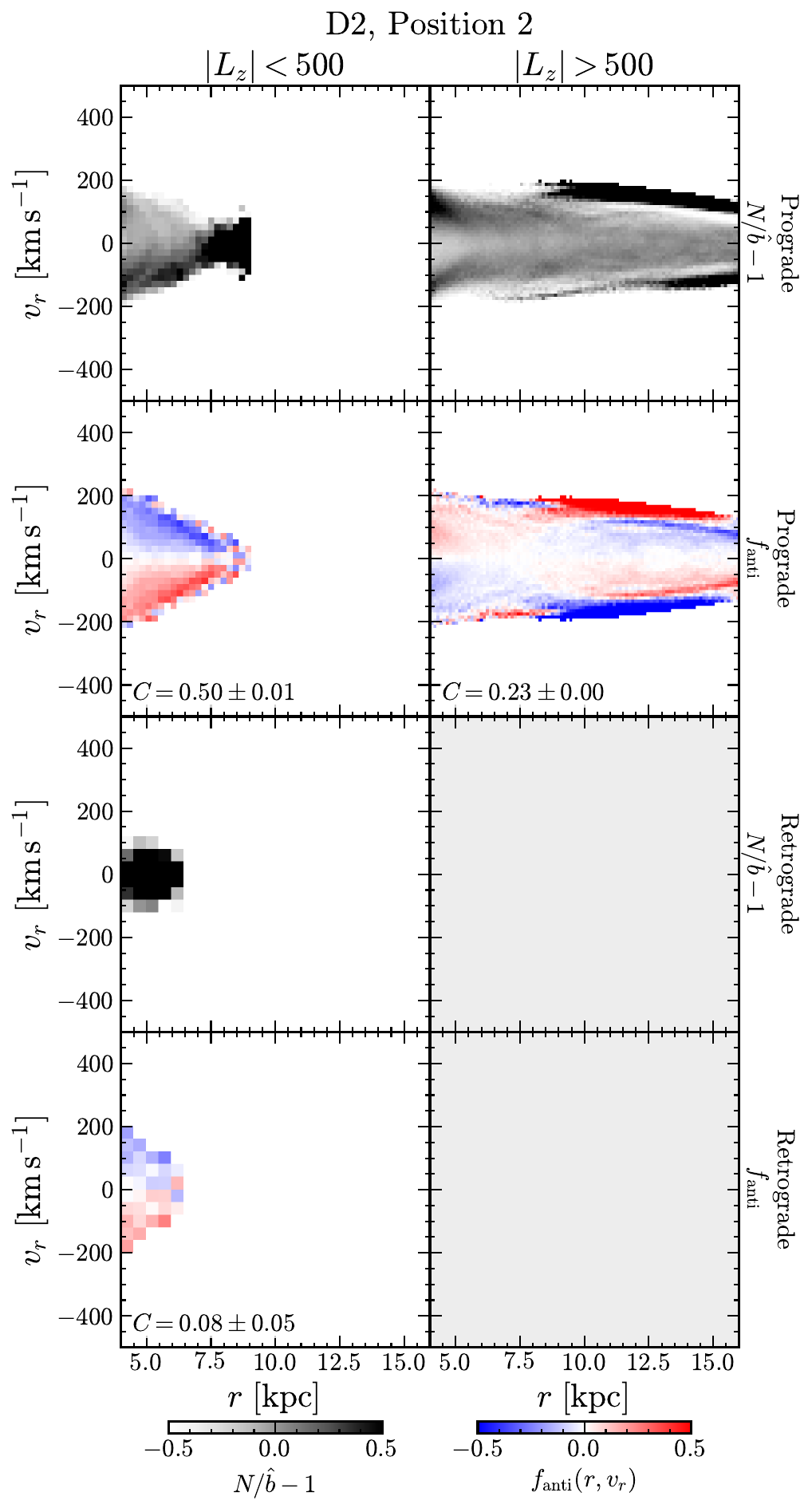}
    \caption{Present-day disk particles of the D2 model of \citet{Hunt_2021} in $4~{\kpc}<r<16$~\kpc. Columns: low ($|L_{z}|<500$~\kpc~\kms) and high ($|L_{z}|>500$~\kpc~\kms) angular momentum. Rows: $N/\hat b-1$ and $f_{\rm anti}$ of prograde (top two rows) and retrograde (bottom two rows) particles, with the global $C$ of each panel. The high-$L_{z}$ retrograde panels are empty.}
    \label{fig:d2}
\end{figure}

The analytical model and the test-particle simulations simplify the problem considerably and may neglect important physical processes. In the analytical calculation, the bar is a small, rigidly rotating perturbation, and most quantities, such as the actions, are computed in the isochrone potential \citep{Dillamore_2024}. Test-particle simulations are a reasonable way to explore the evolution of orbits in a given potential, but they do not follow the co-evolution of the stellar disk, the bar and the halo, for which self-gravity must be taken into account. Conservation of the total energy matters especially for the formation of a bar, which takes time. For instance, the chevrons of the flattened rotating component extend to Galactocentric radii of $\approx40$~\kpc, near the outer boundary of the stellar halo, because particles gain energy as the bar slows down and the total energy of the system increases. We therefore also examine self-consistent bars in N-body simulations.

We simulate isolated galaxies with a stellar disk, a stellar halo and a DM halo, in which a bar forms from the disk. Four models vary the kinematic temperature of the disk, with central radial velocity dispersions $\sigma_{r,0}=50$, 70, 100 and 150~\kms. The simulations run for 10~Gyr with \texttt{Gadget4}, and all initial conditions are generated with \texttt{Agama} with parameters listed in Table~\ref{tab:nbody}. The stellar halo and the DM halo follow the Milky Way model of \citet{Sormani_2022} used in Section~\ref{sec:testparticle}. As in Section~\ref{sec:mergers}, we increase the mass and the number of particles of the stellar halo to enhance the visibility of its potential chevrons.

All four models form typical decelerating bars, whose pattern speeds are shown by the dashed lines in Figure~\ref{fig:patternspeed}. We show each bar from $t=2$~Gyr. Before then the bar is still growing and its pattern speed is poorly determined. The pattern speeds of these bars are much lower than those of the test-particle simulations and than the observed values \citep[e.g.][]{Portail_2016, Bovy_2019, Sanders_2019, Clarke_2019, Binney_2020, Zhang_2024, Dillamore_2025, Alice_2026}. Fitting Equation~(\ref{eq:patternspeed}) to their evolution gives $\eta\approx0.008$--$0.010$, i.e.\ extremely rapidly decelerating bars.

The third column of Figure~\ref{fig:views} shows the present-day density of the model with a cold disk ($\sigma_{r,0}=50$~\kms), including disk and halo stars. With a well-defined bar, the bar angle can be aligned precisely. We place the Sun at positions 2 and 8, at $30^{\circ}$ from the major axis of the bar as in Section~\ref{sec:testparticle}, to compute the heliocentric distance in the selection function and, since the bar is bisymmetric, show the results only for position 2.

Figure~\ref{fig:nbody} shows the prograde disk and stellar halo particles of the four N-body models in the radial phase-space. Prograde particles show prominent chevron-like features in density, with significant asymmetries in both the high and the low angular momentum populations. The high angular momentum population ($L_{z}>500$~\kpc~\kms) has more particles with $v_{r}>0$ within $4~{\kpc}<r<16$~\kpc. The low angular momentum population ($0<L_{z}<500$~\kpc~\kms) has more particles with $v_{r}<0$ along the chevron, a pattern that closely resembles the observations. The turning point lies at $r\approx10$~\kpc, but depends on the initial temperature of the disk: hotter disks have more extended chevrons. This chevron-like feature is the envelope of the low-$L_{z}$ population, which moves outward with $\sigma_{r,0}$. Without external perturbations, an important source of dynamical heating, the disks remain dominated by rotation. Retrograde particles with high angular momentum ($L_{z}<-500$~\kpc~\kms) are therefore almost absent, and retrograde particles with low angular momentum (not shown) are distributed almost smoothly in the radial phase-space, without chevrons. The stellar halos are smooth in the radial phase-space and form no coherent chevrons.

We find only one chevron in prograde disk stars with low angular momentum, rather than the several chevrons of Section~\ref{sec:testparticle}. There are probably two reasons for this. First, the pattern speed evolves very differently. The N-body bars rotate much more slowly and decelerate much faster than the bars of the test-particle simulations as shown in Figure~\ref{fig:patternspeed}. A higher initial pattern speed gives a smaller corotation radius and a shorter bar. As the bar slows down, it sweeps more stars from the central region outward and traps more of them on resonant orbits. A larger deceleration rate $\eta$, on the other hand, narrows the energy range of the resonant orbits (Section~\ref{sec:theory}), so that a smaller fraction of stars is trapped. The test-particle models B4 and B5 test these two effects separately.

Second, the resolution of the simulations may be insufficient to trap enough particles on resonant orbits. We therefore also examined the high-resolution D2 model of \citet{Hunt_2021}, with about a billion particles. More importantly, its bar evolves much like the bars of our test-particle simulations (gray dashed line in Figure~\ref{fig:patternspeed}), with $\eta\approx0.004$ from Equation~(\ref{eq:patternspeed}). With a high initial pattern speed and a low deceleration rate, we expect more particles to be swept onto resonant orbits, and the higher resolution should enhance the signal of phase-space substructure. However, its disk particles resemble those of our N-body models rather than the predictions of the analytical calculation and the test-particle simulations. Because of its size, we analyze only the present-day snapshot of D2. As in the N-body models, the low-$L_{z}$ prograde particles fill a single chevron-like envelope that turns at $r\approx9$~\kpc, with more particles at $v_{r}<0$ along it, and retrograde particles are rare. For the solar position at position~2, the global causticality is $C=0.50\pm0.01$ for the low-$L_{z}$ prograde particles, $C=0.230\pm0.003$ for the high-$L_{z}$ prograde particles and $C=0.08\pm0.05$ for the low-$L_{z}$ retrograde particles. The low-$L_{z}$ prograde value is much larger than in the N-body disks ($C=0.06$--$0.12$) and lies between the observed metal-poor ($C=0.25$) and metal-rich ($C=0.76$) values, but coincides with the combined value $C=0.54\pm0.02$.

\section{Time Evolution of the Asymmetry}
\label{sec:evolution}

\begin{figure*}[t]
\centering
\includegraphics[width=\textwidth]{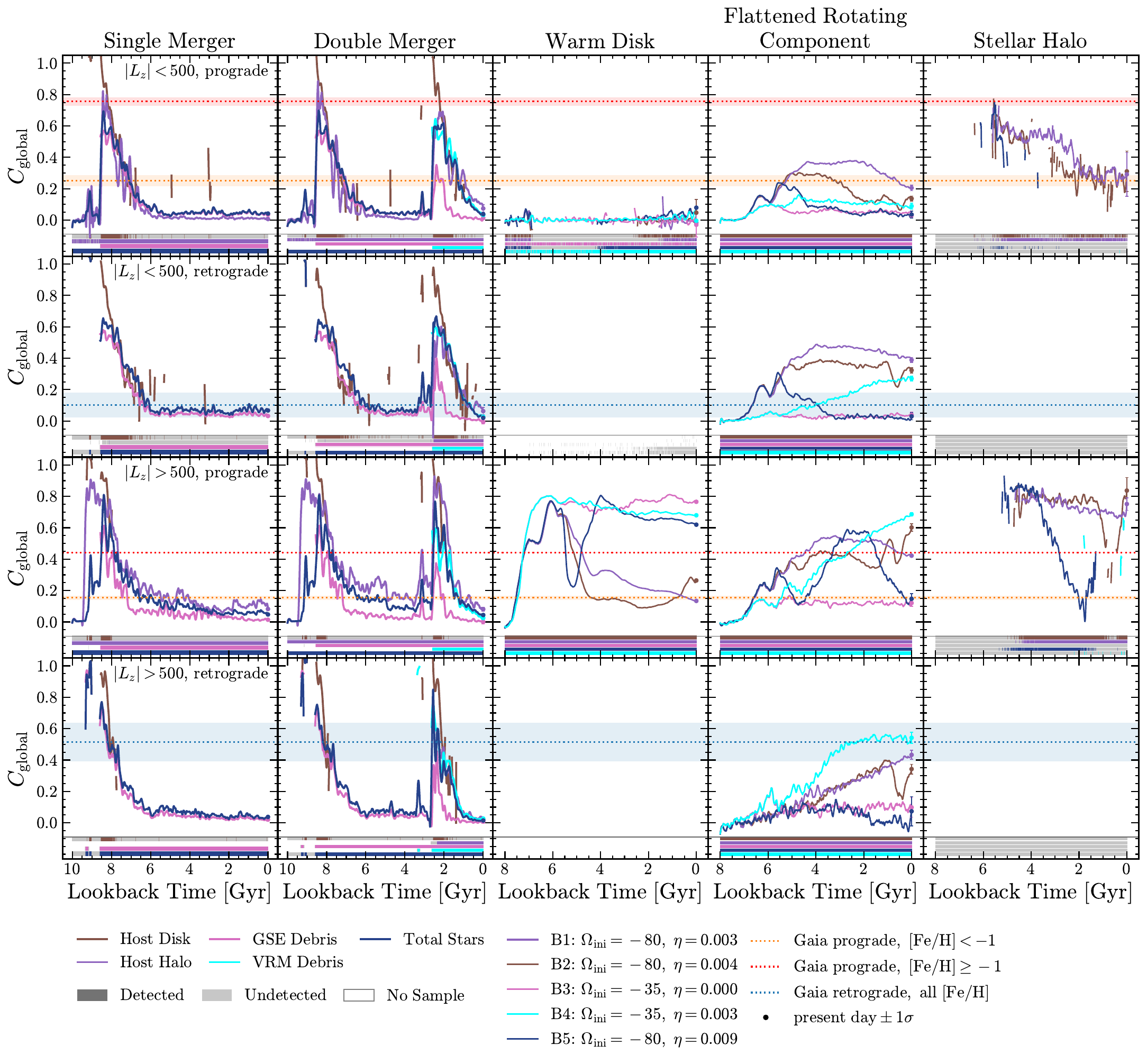}
\caption{Evolution of the global causticality $C$ in $4~{\kpc}<r<16$~\kpc. Rows: prograde and retrograde particles with low ($|L_{z}|<500$~\kpc~\kms, top two rows) and high ($|L_{z}|>500$~\kpc~\kms, bottom two rows) angular momentum. Left two columns: single- and double-merger N-body runs, for the host disk (brown), host halo (purple), GSE debris (magenta), VRM debris (cyan) and all stars (dark blue). Right three columns: test-particle bar models for the warm disk, the flattened rotating component and the stellar halo, colored by bar model. The dotted lines and shaded bands mark the observed values. The strips below each panel indicate whether the signal is detected. The merger runs use all particles in $4~{\kpc}<r<16$~{\kpc} while the bar models use the selection function of Equation~(\ref{eq:selection}).}
\label{fig:C_evolution}
\end{figure*}

Chevrons formed by mergers mix and become smooth through phase mixing and dynamical friction, whereas those formed by bar resonances remain coherent and nearly unchanged while the bar evolves. This is the key difference between the two mechanisms, and comparing the observed chevrons with the evolution predicted by each offers insight into their formation history. Chevrons or shells created by mergers are generally less sharply defined and no longer lie along surfaces of constant Galactocentric radius \citep[e.g.][]{Hernquist_1988, Sanderson_2013}. Figure~\ref{fig:C_evolution} shows the evolution of the global causticality of low and high angular momentum particles in the same radial range as the observations, with the observed values as dotted lines and shaded bands.

The left two columns show the merger cases. Before the ancient merger, the host disk, the host halo and all stars combined have $C\lesssim0.2$, i.e.\ nearly symmetric distributions for both prograde and retrograde particles. We show all stars combined because the angular momentum cut cannot separate the disk from the halo in the observations, although this combination may be affected by the resolution of the simulations. The retrograde host disk of the single-merger run has too few particles to measure $C$ before the merger. The causticality rises sharply at each collision, to $C\approx0.6$--$0.8$ for the host disk, the host stellar halo, the debris and all stars, and then decays due to mixing. In both runs, all components fall to the observed prograde value (metal-poor) within $\sim1$~Gyr of a merger and to the observed retrograde value within $\sim2$--3~Gyr. At the present day, all stars have $C=0.05$ (prograde) and $0.09$ (retrograde) in the single-merger run and $0.04$ and $0.02$ in the double-merger run, and the debris has $C\leq0.05$. A merger $\gtrsim2$--$3$~Gyr old, whether the ancient GSE or a VRM-like merger $2.5$~Gyr ago, therefore leaves symmetric chevrons, as observed for metal-poor stars and for retrograde stars. In particular, our VRM-like debris is already symmetric at the present day, so the observed asymmetry does not require a recent merger.

The right three columns show the results of test-particle bar models. The prograde warm disk with low angular momentum has $C\approx0$ in every model, and its retrograde counterpart has too few particles to measure. The flattened rotating component develops a significant, sustained asymmetry only for a bar that forms fast and decelerates slowly. B1 and B2 end with the most prominent causticality and B4 with a weaker one, while B3 and B5 remain nearly symmetric. The formation of prominent asymmetric chevrons therefore requires a high initial pattern speed, to sweep stars from the inner region of the Galaxy, and a low deceleration rate, for efficient trapping, consistent with Section~\ref{sec:testparticle}. The retrograde flattened component in B1 reaches $C\approx0.4$, above the observed retrograde value, whereas the steadily rotating bar B3 and the rapidly decelerating bar B5 leave it nearly symmetric, like the observed retrograde chevrons. The stellar halo responds weakly to the bar. The causticality is noisy, declines during the evolution of the bar, and is not significantly detected for most of the time. The bar thus reproduces the sense of the prograde asymmetry, but in its current form not its amplitude.

\begin{figure*}[t]
\centering
\includegraphics[width=\textwidth]{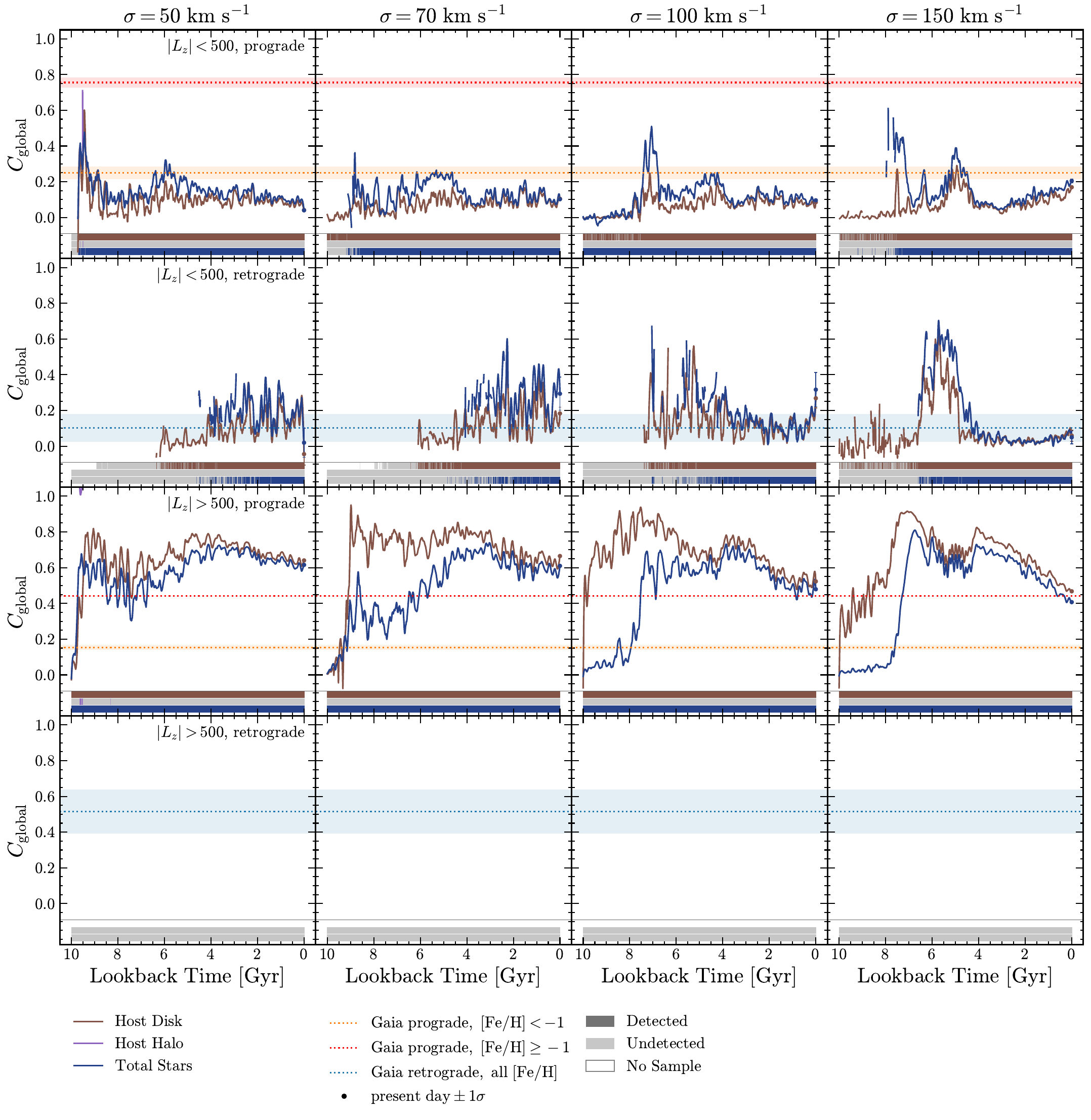}
\caption{Evolution of the global causticality $C$ in $4~{\kpc}<r<16$~\kpc\ for the isolated N-body models with $\sigma_{r,0}=50$, 70, 100 and 150~\kms\ (columns). Rows: prograde and retrograde particles with low ($|L_{z}|<500$~\kpc~\kms, top two rows) and high ($|L_{z}|>500$~\kpc~\kms, bottom two rows) angular momentum for the stellar disk (brown), the stellar halo (purple) and all stars (dark blue). The curves are smoothed over 0.2~Gyr where the signal is detected ($S\geq5$). The dotted lines, shaded bands and strips are as in Figure~\ref{fig:C_evolution}.}
\label{fig:C_nbody}
\end{figure*}

Figure~\ref{fig:C_nbody} shows the same evolution for the isolated N-body models of Section~\ref{sec:nbody}, with the observer at position~2 at every snapshot. Their stellar halos are not detected, except briefly when the bar forms in the coldest model, so we discuss the disk and all stars. For prograde particles with low angular momentum, $C$ rises while the bar forms, to $C=0.36$--$0.61$ for all stars, and decays within $\sim1$~Gyr. In the hottest disk, it rises once more about 5~Gyr ago. Over the last 6~Gyr, $C$ of all stars stays below 0.4, with a median of 0.12--0.14, close to the observed metal-poor value ($C=0.25\pm0.04$) and far below the metal-rich one ($C=0.76\pm0.03$). These bars therefore produce only a transient asymmetry while they form, as does the test-particle bar B5 with a similar deceleration rate. Retrograde particles with low angular momentum are detected only intermittently, and their causticality is noisy, mostly $C\lesssim0.3$ with short episodes up to 0.6--0.7. Prograde particles with high angular momentum, in contrast, become strongly asymmetric ($C=0.82$--$0.95$ in the disk) when the bar forms and remain so, with $C=0.48$--$0.67$ in the disk at the present day, above the observed metal-rich value ($C=0.44$).

\section{Discussion}
\label{sec:discussion}

\subsection{Chevrons driven by mergers versus the observations}
\label{sec:merger_vs_obs}

A merger strongly disturbs the host galaxy, particularly a major merger with a large mass ratio between the satellite and the host (e.g.\ above 1:10). We therefore expect a response of the in-situ stars, in the stellar disk and halo, in addition to the debris of the merger, whose phase mixing and dynamical friction leave their imprint there. Debris from ancient mergers, such as the GSE, has had more time to mix and is smoother in phase-space, whereas more recent mergers, such as the VRM, leave more coherent structures. Comparing the chevrons of our single- and double-merger runs with the observations:
\begin{itemize}
    \item The stellar halo is dominated by random motion and phase-mixes quickly, so its distribution in the radial phase-space becomes smooth within $\sim1$--2~Gyr of a merger. Neither run forms chevrons in the stellar halo, so the observed chevrons cannot be attributed to an in-situ stellar halo disturbed by mergers.
    \item Chevrons of a recent merger are asymmetric and have a positive caustic velocity at their turning point. In the inner region ($4~{\kpc}<r<16$~\kpc), the debris of the ancient merger is nearly mixed and its chevrons are symmetric, as are the observed metal-poor chevrons, whereas the debris of the recent merger forms chevrons whose asymmetry depends on the observer's position. Neither produces an asymmetry confined to prograde stars. Accreted debris also contains few metal-rich stars, so the metal-rich asymmetric chevrons are unlikely to be debris. More coherent debris chevrons may be found in the outer Galaxy, or in the orbits of specific stars that may belong to the debris \citep[e.g.][]{Wu_2023}.
\end{itemize}

\subsection{Chevrons driven by bar resonances versus the observations}
\label{sec:tensions}

Bar resonances have been detected in the observed phase-space, for example as ridges in $J_{R}-J_{\phi}$ space \citep[e.g.][]{Chiba_2021, Kawata_2021, Dillamore_2024}. Our fiducial bar reproduces the sense of the observed prograde asymmetry, an excess at $v_{r}<0$ in the flattened rotating component, but several discrepancies remain.

\paragraph{Which stars are trapped} Both the test-particle and the N-body simulations show that it is difficult for the bar to capture stars of the stellar halo into resonant orbits. The asymmetric chevrons of the bar models come from the flattened rotating component, a hot but net-rotating population, which is consistent with the metal-rich, in-situ nature of the observed asymmetric chevrons.

\paragraph{How asymmetric are the chevrons} The fiducial bar gives $C=0.20\pm0.02$ at the present day for the flattened component, well below the $C\approx0.8$ observed for metal-rich prograde stars.

\paragraph{Missing retrograde resonant chevron} Analytical calculations and simulations show that prograde stars populate two resonant groups (high and low $L_{z}$) and retrograde stars one. The bar therefore predicts asymmetric chevrons for both prograde and retrograde stars. Model B1 predicts an asymmetric retrograde chevron near $r\approx8$~\kpc, and its retrograde flattened component has $C\approx0.4$. About 16,400 metal-rich retrograde stars in the Gaia sample show no significant chevron, and the observed retrograde chevrons are symmetric.

\paragraph{High angular momentum} Kinematically colder populations respond more strongly to the bar \citep{Toomre_1964, Debattista_2017, Fragkoudi_2017, Boin_2024}, so stars with high $L_{z}$ should be trapped more easily than those with low $L_{z}$, and bar-driven chevrons should be easier to find in kinematically cold stars. The warm disk of B1 indeed forms an asymmetric high-$L_{z}$ chevron whose asymmetry changes sign near $r\approx12.5$~\kpc. The observed high-$L_{z}$ stars show no chevrons: the asymmetry of the metal-rich ones changes sign near $r\approx R_{0}$, but it is not chevron-like. The high-$L_{z}$ prograde disks of our N-body models are asymmetric from the formation of the bar onward, with $C=0.48$--$0.67$ at the present day, more than the observed metal-rich stars ($C=0.44$).

\paragraph{Self-consistent bars} Our N-body bars rotate too slowly and decelerate too fast to trap stars. Their time evolution shows that the asymmetry rises while the bar forms and decays within $\sim1$~Gyr to $C\approx0.1$ for prograde low angular momentum stars, close to the symmetric metal-poor chevrons. The test-particle bar B5, with a similar deceleration rate, behaves in the same way, whereas the flattened component of the slowly decelerating B1 keeps $C=0.20$--$0.38$ over the last 5~Gyr. A rapidly decelerating bar therefore leaves only a transient asymmetry, tied to its formation, and cannot sustain the observed asymmetry of the metal-rich prograde chevrons. The D2 model of \citet{Hunt_2021}, whose bar history is closer to B1, shows no resonant chevrons either. A self-consistent simulation with a Milky Way-like bar and a hot, eccentric in-situ population is needed to confirm the significance of bar resonance.

\section{Conclusions}
\label{sec:conclusions}

In this study, we examined the chevrons in the radial phase-space of the local Gaia DR3 RVS sample and their possible formation mechanisms. We measured their asymmetry about $v_{r}=0$ with a noise-debiased causticality, as a function of metallicity and sense of rotation. To investigate chevrons driven by mergers, we ran two N-body simulations of typical mergers: a single ancient GSE-like merger about 10~Gyr ago, and the same merger followed by a recent VRM-like merger about 3~Gyr ago. We examined the chevrons of the stellar disk, the in-situ halo and the merger debris. Following \citet{Chiba_2021} and \citet{Dillamore_2024}, we derived the equations of motion of particles near the resonances of a decelerating bar and described the resonant populations of prograde and retrograde stars. We then examined the chevrons formed by bar resonances with test-particle simulations for bars with different initial pattern speeds and deceleration rates, including a steadily rotating bar, and checked whether such chevrons form in N-body simulations of isolated galaxies with cold or hot disks, in which a bar forms spontaneously, and in the high-resolution D2 model of \citet{Hunt_2021}. Our main conclusions are as follows:
\begin{itemize}
    \item The chevrons of low angular momentum stars in $4~{\kpc}<r<16$~\kpc\ are symmetric about $v_{r}=0$ for retrograde stars and asymmetric for prograde stars, with more stars at $v_{r}<0$. The asymmetry is confined to metal-rich prograde stars ($-1<{\feh}<-0.25$, $C\approx0.8$). Metal-poor chevrons are symmetric for both prograde and retrograde stars, and metal-rich retrograde stars show no significant chevrons.
    \item Radial mergers efficiently create chevrons in the merger debris and in the in-situ disk. These chevrons have positive caustic velocities at their turning points and are significantly asymmetric about $v_{r}=0$, but phase mixing and dynamical friction erase their asymmetry within $1$--$3$~Gyr, for both ancient and recent mergers. Phase-mixed debris from the GSE, and/or from a VRM-like merger, naturally explains the symmetric metal-poor chevrons, but cannot sustain the prograde asymmetry, and mergers produce the same asymmetry in prograde and retrograde stars. The observed asymmetry is therefore not evidence for a recent merger.
    \item A steadily rotating bar forms almost no coherent chevrons, whereas a decelerating bar forms distinct chevrons in local stars. Prograde resonant orbits include two populations, at high and low $L_{z}$. Both of them form asymmetric chevrons, dominated by stars with $v_{r}>0$ at high $L_{z}$ and with $v_{r}<0$ at low $L_{z}$. Retrograde stars form only one resonant population, similar to the low-$L_{z}$ prograde one, including an asymmetric chevron of stars with small radial actions near $r\approx8$~\kpc. The caustic velocities of these chevrons vanish, which distinguishes them from those formed by mergers. Only a bar that formed with a high initial pattern speed and decelerates slowly ($\eta\approx0.003$) produces asymmetric prograde chevrons in a hot, eccentric, net-rotating population, while the asymmetry of chevrons formed by rapidly decelerating bars is much weaker.
    \item The bars that form in our isolated N-body galaxies rotate too slowly and decelerate too fast ($\eta\approx0.009$) to trap stars, and neither they nor the D2 model of \citet{Hunt_2021} show significant resonant chevrons. The chevron-like features of their disks are the envelope of the dynamically heated low-$L_{z}$ population.
    \item We therefore propose two origins: symmetric chevrons trace accreted debris, and asymmetric prograde chevrons trace bar resonances acting on the heated in-situ population. Remaining tensions are the amplitude of the asymmetry, the retrograde resonant chevron that the bar predicts but that is not observed, and the absence of significant resonant chevrons in self-consistent N-body bars. Using Gaia DR4, which provides approximately 85 million sources with radial velocity measurements, we expect to understand the radial chevrons of the Milky Way and thus constrain the bar properties and merger history better in the future.
\end{itemize}

\begin{acknowledgments}
    The research presented here is partially supported by the National Natural Science Foundation of China under grant Nos. 12625301, 12533004, 11773052; by China Manned Space Program with grant no. CMS-CSST-2025-A11; by the ``111'' Project of the Ministry of Education of China under grant No. B20019; and by Office of Science and Technology, Shanghai Municipal Government with grant Nos. 24DX1400100 and ZJ2023-ZD-001. H.Z. is supported by the T.D.~Lee scholarship and the China Scholarship Council (CSC). X.-X.X. acknowledges the support from National Key Research and Development Program of China No. 2019YFA0405504, National Natural Science Foundation of China (NSFC) under grants No. 11988101, CAS Project for Young Scientists in Basic Research grant No. YSBR-062, and China Manned Space Project with No. CMS-CSST-2021-B03. V.B. acknowledges support from the Leverhulme Research Project Grant RPG-2021-205: “The Faint Universe Made Visible with Machine Learning”.

This work has made use of data from the European Space Agency (ESA) mission {\gaia} (\url{https://www.cosmos.esa.int/gaia}), processed by the {\gaia} Data Processing and Analysis Consortium (DPAC, \url{https://www.cosmos.esa.int/web/gaia/dpac/consortium}). Funding for the DPAC has been provided by national institutions, in particular the institutions participating in the {\gaia} Multilateral Agreement.

This work made use of the Gravity Supercomputer at the Department of Astronomy, Shanghai Jiao Tong University.
\end{acknowledgments}

\appendix

\section{Choice of the Solar Position}
\label{app:observer}

\begin{figure*}[t]
    \centering
    \includegraphics[width=0.24\textwidth]{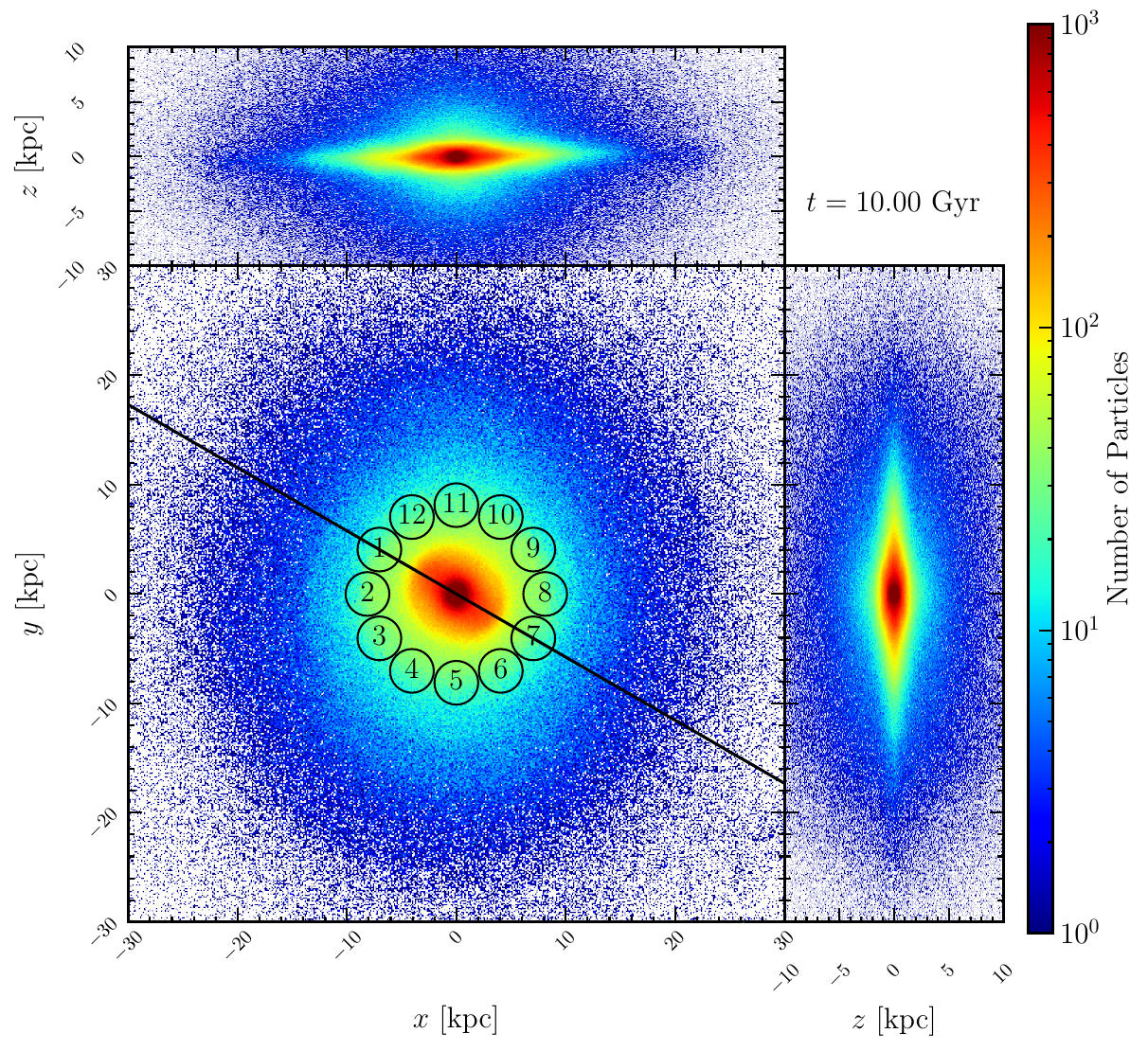}\hfill
    \includegraphics[width=0.24\textwidth]{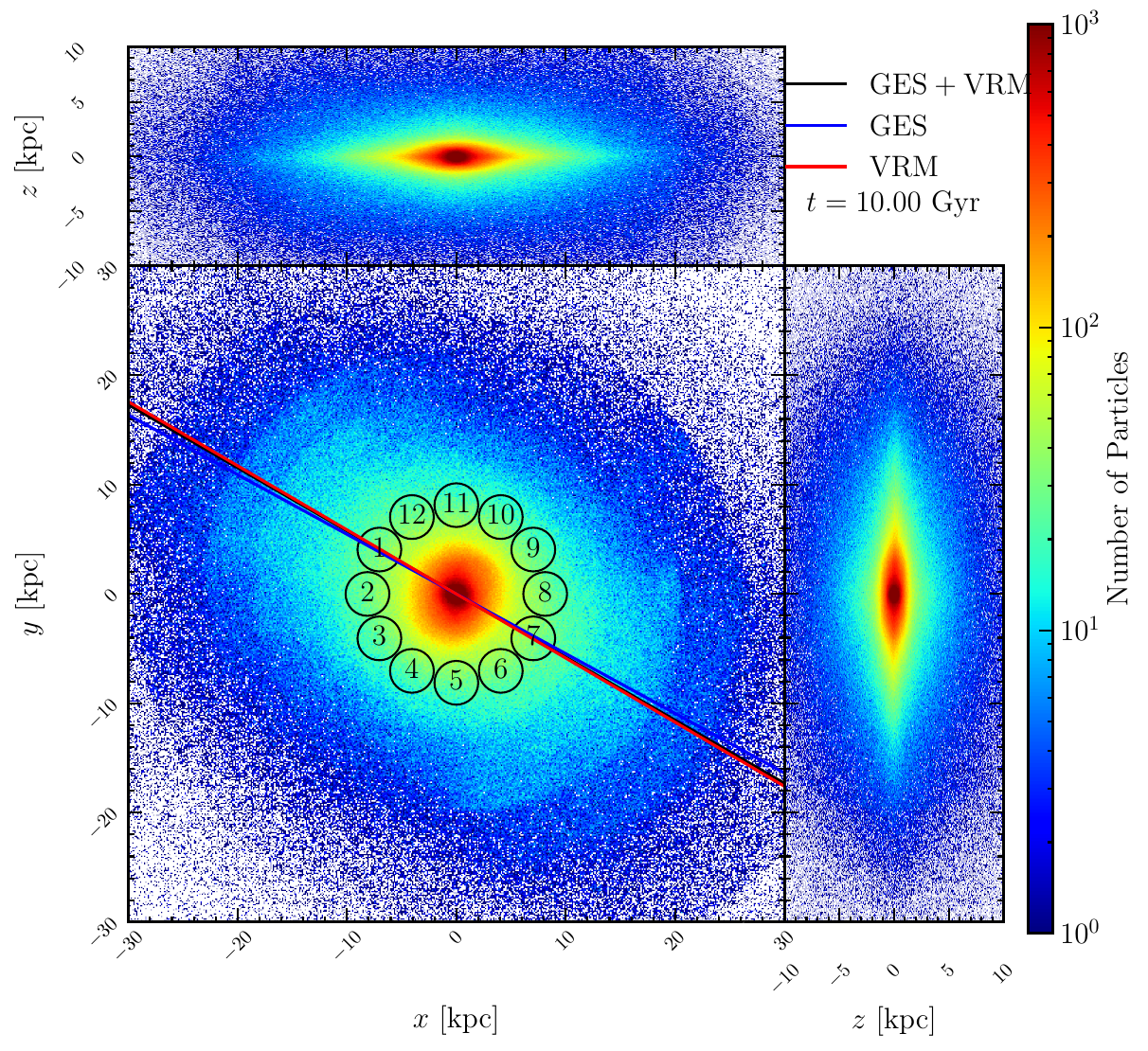}\hfill
    \includegraphics[width=0.24\textwidth]{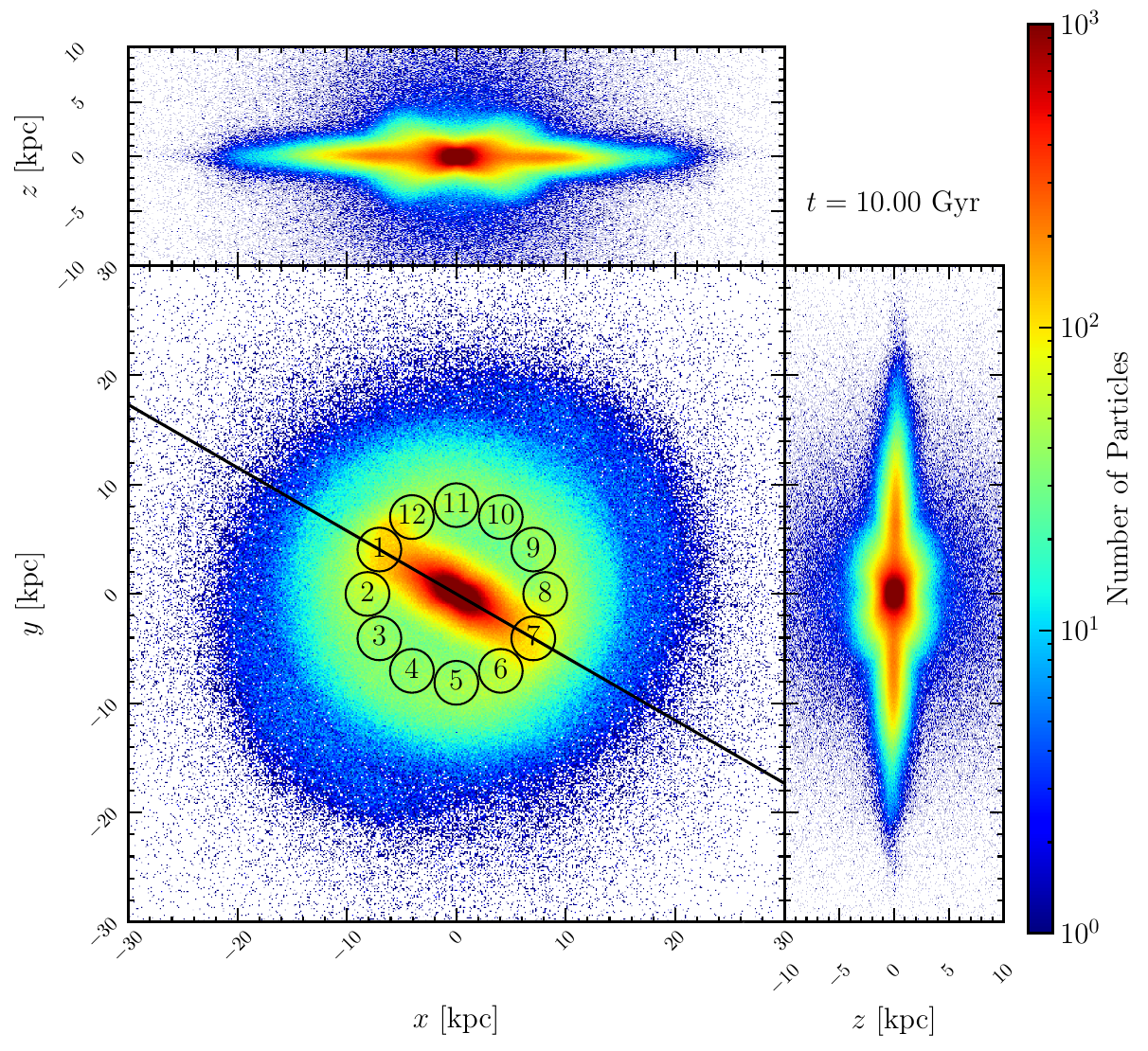}\hfill
    \includegraphics[width=0.24\textwidth]{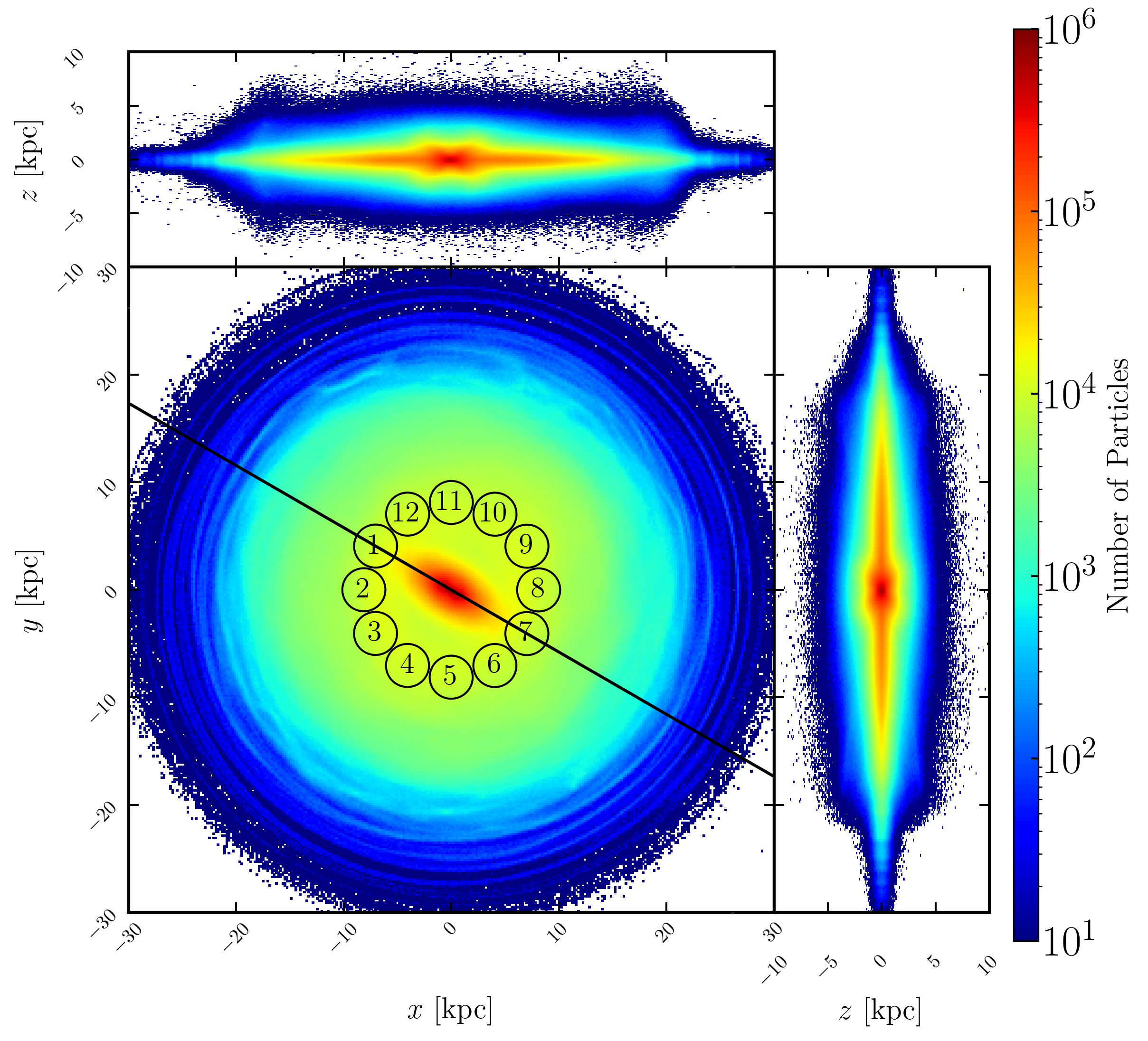}
    \caption{Present-day face/edge-on stellar density of the single merger (column 1), double merger (column 2), isolated N-body model with $\sigma_{r,0}=50$~\kms\ (column 3) and of the D2 model of \citet{Hunt_2021} (column 4). Solid lines mark the characteristic elongated direction of merger debris or the major axis of the bar. Circles of radius 2~\kpc\ mark the twelve solar positions, spaced by $30^{\circ}$ in bar angle.}
    \label{fig:views}
\end{figure*}

Figure~\ref{fig:views} shows the present-day stellar density of the single merger, double merger, isolated N-body model with $\sigma_{r,0}=50$~\kms\ and of the D2 model of \citet{Hunt_2021}, the characteristic elongated direction of the merger debris, the major axis of the bar, and the twelve solar positions. Only the bar models use these positions (Section~\ref{sec:nbody}); the merger runs use all particles in $4~{\kpc}<r<16$~\kpc\ (Section~\ref{sec:single_merger}).

\section{Radial profiles of the causticality}
\label{app:Cr}

\begin{figure*}[t]
    \centering
    \includegraphics[width=\textwidth]{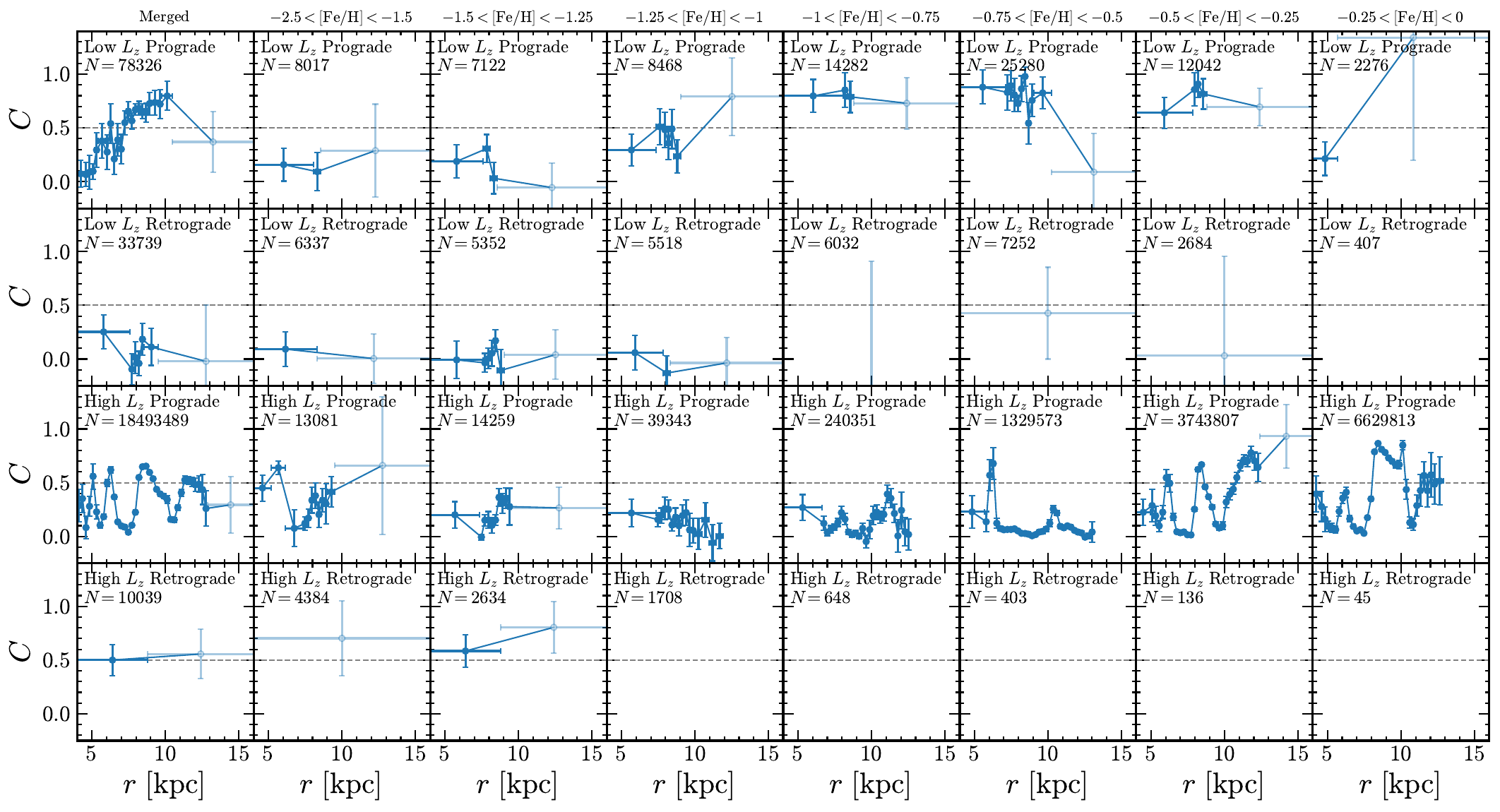}
    \caption{Causticality of the Gaia DR3 RVS sample as a function of Galactocentric radius, for the four $L_{z}$ populations (rows) and metallicity bins (columns). The number of stars in each population is given in the panels. Light symbols are below $5\sigma$.}
    \label{fig:Cr}
\end{figure*}

Figure~\ref{fig:Cr} shows $C$ in radial groups, formed by merging adjacent 0.24~\kpc\ bins outward from $r=4$~\kpc\ until each reaches $S\geq5$. The remaining outer radii form one final group. The metal-rich prograde low-$L_{z}$ stars are asymmetric at all radii between $r\approx5$ and $10$~\kpc, whereas the metal-poor and retrograde ones are consistent with $C\approx0$.

\bibliography{Chevrons}

@misc{Alice_2026,
      title={Twisted resonant orbits: Quantifying the deceleration of the Galactic bar}, 
      author={Alice Archer and Adam Dillamore and Hanyuan Zhang and Vasily Belokurov},
      year={2026},
      eprint={2611.25039},
      archivePrefix={arXiv},
      primaryClass={astro-ph.GA},
      url={https://arxiv.org/abs/2611.25039}, 
}

@article{Davies_2025,
	author = {Davies, Elliot Y and Belokurov, Vasily and Kravtsov, Andrey and Monty, Stephanie and Myeong, GyuChul and Evans, N Wyn and Kane, Sarah G},
	doi = {10.1093/mnras/staf558},
	eprint = {https://academic.oup.com/mnras/article-pdf/539/2/1201/62886055/staf558.pdf},
	issn = {0035-8711},
	journal = {Monthly Notices of the Royal Astronomical Society},
	month = {05},
	number = {2},
	pages = {1201-1219},
	title = {Blind source separation of the stellar halo},
	url = {https://doi.org/10.1093/mnras/staf558},
	volume = {539},
	year = {2025}}

@misc{Zhang_2026,
      title={Eos: a merger-induced starburst at the dawn of Galactic low-$\alpha$ disc formation}, 
      author={Han-Yuan Zhang and Vasily Belokurov and Sarah G. Kane and João A. S. Amarante},
      year={2026},
      eprint={2611.25023},
      archivePrefix={arXiv},
      primaryClass={astro-ph.GA},
      url={https://arxiv.org/abs/2611.25023}, 
}

@article{Zhang_2023,
	author = {Zhang, Xiangyu and Green, Gregory M and Rix, Hans-Walter},
	doi = {10.1093/mnras/stad1941},
	eprint = {https://academic.oup.com/mnras/article-pdf/524/2/1855/50877958/stad1941.pdf},
	issn = {0035-8711},
	journal = {Monthly Notices of the Royal Astronomical Society},
	month = {09},
	number = {2},
	pages = {1855-1884},
	title = {Parameters of 220 million stars from Gaia BP/RP spectra},
	url = {https://doi.org/10.1093/mnras/stad1941},
	volume = {524},
	year = {2023}}

@article{Sanderson_2013,
	author = {Sanderson, Robyn E. and Helmi, Amina},
	doi = {10.1093/mnras/stt1307},
	eprint = {https://academic.oup.com/mnras/article-pdf/435/1/378/3879385/stt1307.pdf},
	issn = {0035-8711},
	journal = {Monthly Notices of the Royal Astronomical Society},
	month = {08},
	number = {1},
	pages = {378-399},
	title = {An analytical phase-space model for tidal caustics},
	url = {https://doi.org/10.1093/mnras/stt1307},
	volume = {435},
	year = {2013}}

@article{Hernquist_1988,
	adsurl = {https://ui.adsabs.harvard.edu/abs/1988ApJ...331..682H},
	author = {{Hernquist}, Lars and {Quinn}, P.~J.},
	doi = {10.1086/166592},
	journal = {\apj},
	month = aug,
	pages = {682},
	title = {{Formation of Shell Galaxies. I. Spherical Potentials}},
	volume = {331},
	year = 1988}

@article{Iulia_2018,
	author = {Simion, Iulia T and Belokurov, Vasily and Koposov, Sergey E and Sheffield, Allyson and Johnston, Kathryn V},
	doi = {10.1093/mnras/sty499},
	eprint = {https://academic.oup.com/mnras/article-pdf/476/3/3913/24510981/sty499.pdf},
	issn = {0035-8711},
	journal = {Monthly Notices of the Royal Astronomical Society},
	month = {02},
	number = {3},
	pages = {3913-3923},
	title = {Spectroscopic follow-up of the Hercules--Aquila Cloud},
	url = {https://doi.org/10.1093/mnras/sty499},
	volume = {476},
	year = {2018}}

@article{Bullock_2005,
	author = {Bullock, James S. and Johnston, Kathryn V.},
	doi = {10.1086/497422},
	journal = {The Astrophysical Journal},
	month = {dec},
	number = {2},
	pages = {931},
	title = {Tracing Galaxy Formation with Stellar Halos. I. Methods},
	url = {https://dx.doi.org/10.1086/497422},
	volume = {635},
	year = {2005}}

@article{Bailer-Jones_2021,
	author = {Bailer-Jones, C. A. L. and Rybizki, J. and Fouesneau, M. and Demleitner, M. and Andrae, R.},
	doi = {10.3847/1538-3881/abd806},
	journal = {The Astronomical Journal},
	month = {feb},
	number = {3},
	pages = {147},
	publisher = {The American Astronomical Society},
	title = {Estimating Distances from Parallaxes. V. Geometric and Photogeometric Distances to 1.47 Billion Stars in Gaia Early Data Release 3},
	url = {https://dx.doi.org/10.3847/1538-3881/abd806},
	volume = {161},
	year = {2021}}

@article{Mackereth_2020,
	author = {Mackereth, J Ted and Bovy, Jo},
	doi = {10.1093/mnras/staa047},
	eprint = {https://academic.oup.com/mnras/article-pdf/492/3/3631/31959634/staa047.pdf},
	issn = {0035-8711},
	journal = {Monthly Notices of the Royal Astronomical Society},
	month = {01},
	number = {3},
	pages = {3631-3646},
	title = {Weighing the stellar constituents of the galactic halo with APOGEE red giant stars},
	url = {https://doi.org/10.1093/mnras/staa047},
	volume = {492},
	year = {2020}}

@article{Deason_2019,
	author = {Deason, Alis J and Belokurov, Vasily and Sanders, Jason L},
	doi = {10.1093/mnras/stz2793},
	eprint = {https://academic.oup.com/mnras/article-pdf/490/3/3426/30338222/stz2793.pdf},
	issn = {0035-8711},
	journal = {Monthly Notices of the Royal Astronomical Society},
	month = {10},
	number = {3},
	pages = {3426-3439},
	title = {The total stellar halo mass of the Milky Way},
	url = {https://doi.org/10.1093/mnras/stz2793},
	volume = {490},
	year = {2019}}

@article{Bland-Hawthorn_2016,
	author = {Bland-Hawthorn, Joss and Gerhard, Ortwin},
	doi = {https://doi.org/10.1146/annurev-astro-081915-023441},
	issn = {1545-4282},
	journal = {Annual Review of Astronomy and Astrophysics},
	number = {Volume 54, 2016},
	pages = {529-596},
	publisher = {Annual Reviews},
	title = {The Galaxy in Context: Structural, Kinematic, and Integrated Properties},
	type = {Journal Article},
	url = {https://www.annualreviews.org/content/journals/10.1146/annurev-astro-081915-023441},
	volume = {54},
	year = {2016}}

@article{Bignone_2019,
	author = {Lucas A. Bignone and Amina Helmi and Patricia B. Tissera},
	doi = {10.3847/2041-8213/ab3e0e},
	journal = {The Astrophysical Journal Letters},
	month = {sep},
	number = {1},
	pages = {L5},
	publisher = {The American Astronomical Society},
	title = {A Gaia-Enceladus Analog in the EAGLE Simulation: Insights into the Early Evolution of the Milky Way},
	url = {https://dx.doi.org/10.3847/2041-8213/ab3e0e},
	volume = {883},
	year = {2019}}

@article{Sahlholdt_2019,
	author = {Christian L. Sahlholdt and Luca Casagrande and Sofia Feltzing},
	doi = {10.3847/2041-8213/ab321e},
	journal = {The Astrophysical Journal Letters},
	month = {aug},
	number = {1},
	pages = {L10},
	publisher = {The American Astronomical Society},
	title = {Characteristics of the Two Sequences Seen in the High-velocity Hertzsprung--Russell Diagram in Gaia DR2*},
	url = {https://dx.doi.org/10.3847/2041-8213/ab321e},
	volume = {881},
	year = {2019}}

@article{Bonaca_2020,
	author = {Ana Bonaca and Charlie Conroy and Phillip A. Cargile and Rohan P. Naidu and Benjamin D. Johnson and Dennis Zaritsky and Yuan-Sen Ting and Nelson Caldwell and Jiwon Jesse Han and Pieter van Dokkum},
	doi = {10.3847/2041-8213/ab9caa},
	journal = {The Astrophysical Journal Letters},
	month = {jul},
	number = {1},
	pages = {L18},
	publisher = {The American Astronomical Society},
	title = {Timing the Early Assembly of the Milky Way with the H3 Survey},
	url = {https://dx.doi.org/10.3847/2041-8213/ab9caa},
	volume = {897},
	year = {2020}}

@article{Donlon_2020,
	author = {Thomas Donlon and Heidi Jo Newberg and Robyn Sanderson and Lawrence M. Widrow},
	doi = {10.3847/1538-4357/abb5f6},
	journal = {The Astrophysical Journal},
	month = {oct},
	number = {2},
	pages = {119},
	publisher = {The American Astronomical Society},
	title = {The Milky Way's Shell Structure Reveals the Time of a Radial Collision},
	url = {https://dx.doi.org/10.3847/1538-4357/abb5f6},
	volume = {902},
	year = {2020}}

@article{Chiba_2000,
	author = {Masashi Chiba and Timothy C. Beers},
	doi = {10.1086/301409},
	journal = {The Astronomical Journal},
	month = {jun},
	number = {6},
	pages = {2843},
	title = {Kinematics of Metal-poor Stars in the Galaxy. III. Formation of the Stellar Halo and Thick Disk as Revealed from a Large Sample of Nonkinematically Selected Stars},
	url = {https://dx.doi.org/10.1086/301409},
	volume = {119},
	year = {2000}}

@article{Villalobos_2008,
	author = {Villalobos, {\'A}lvaro and Helmi, Amina},
	doi = {10.1111/j.1365-2966.2008.13979.x},
	eprint = {https://academic.oup.com/mnras/article-pdf/391/4/1806/4891896/mnras0391-1806.pdf},
	issn = {0035-8711},
	journal = {Monthly Notices of the Royal Astronomical Society},
	month = {12},
	number = {4},
	pages = {1806-1827},
	title = {Simulations of minor mergers -- I. General properties of thick discs},
	url = {https://doi.org/10.1111/j.1365-2966.2008.13979.x},
	volume = {391},
	year = {2008}}

@article{Fragkoudi_2017,
	author = {Fragkoudi, F. and Di Matteo, P. and Haywood, M. and G\'omez, A. and Combes, F. and Katz, D. and Semelin, B.},
	doi = {10.1051/0004-6361/201630244},
	journal = {A\&A},
	pages = {A47},
	title = {Bars and boxy/peanut bulges in thin and thick discs - I. Morphology and line-of-sight velocities of a fiducial model},
	url = {https://doi.org/10.1051/0004-6361/201630244},
	volume = 606,
	year = 2017}

@article{Wu_2023,
	author = {Wenbo Wu and Gang Zhao and Jiang Chang and Xiang-Xiang Xue and Yuqin Chen and Chengdong Li and Xianhao Ye and Chengqun Yang},
	doi = {10.3847/1538-4357/acd33a},
	journal = {The Astrophysical Journal},
	month = {jun},
	number = {2},
	pages = {151},
	publisher = {The American Astronomical Society},
	title = {Detection of Multiple Phase Space Overdensities of GSE Stars by Orbit Integration},
	url = {https://dx.doi.org/10.3847/1538-4357/acd33a},
	volume = {950},
	year = {2023}}

@article{Kawata_2021,
	author = {Kawata, Daisuke and Baba, Junichi and Hunt, Jason A S and Sch{\"o}nrich, Ralph and Ciuc{\u a}, Ioana and Friske, Jennifer and Seabroke, George and Cropper, Mark},
	doi = {10.1093/mnras/stab2582},
	eprint = {https://academic.oup.com/mnras/article-pdf/508/1/728/42565267/stab2582.pdf},
	issn = {0035-8711},
	journal = {Monthly Notices of the Royal Astronomical Society},
	month = {09},
	number = {1},
	pages = {728-736},
	title = {Galactic bar resonances inferred from kinematically hot stars in Gaia EDR3},
	url = {https://doi.org/10.1093/mnras/stab2582},
	volume = {508},
	year = {2021}}

@article{Hunt_2021,
	author = {Hunt, Jason A S and Stelea, Ioana A and Johnston, Kathryn V and Gandhi, Suroor S and Laporte, Chervin F P and B{\'e}dorf, Jeroen},
	doi = {10.1093/mnras/stab2580},
	eprint = {https://academic.oup.com/mnras/article-pdf/508/1/1459/40510892/stab2580.pdf},
	issn = {0035-8711},
	journal = {Monthly Notices of the Royal Astronomical Society},
	month = {09},
	number = {1},
	pages = {1459-1472},
	title = {Resolving local and global kinematic signatures of satellite mergers with billion particle simulations},
	url = {https://doi.org/10.1093/mnras/stab2580},
	volume = {508},
	year = {2021}}

@article{Binney_2020,
	author = {Binney, James},
	doi = {10.1093/mnras/staa1103},
	eprint = {https://academic.oup.com/mnras/article-pdf/495/1/895/33244489/staa1103.pdf},
	issn = {0035-8711},
	journal = {Monthly Notices of the Royal Astronomical Society},
	month = {05},
	number = {1},
	pages = {895-904},
	title = {Trapped orbits and solar-neighbourhood kinematics},
	url = {https://doi.org/10.1093/mnras/staa1103},
	volume = {495},
	year = {2020}}

@article{Clarke_2019,
	author = {Clarke, Jonathan P and Wegg, Christopher and Gerhard, Ortwin and Smith, Leigh C and Lucas, Phil W and Wylie, Shola M},
	doi = {10.1093/mnras/stz2382},
	eprint = {https://academic.oup.com/mnras/article-pdf/489/3/3519/30010510/stz2382.pdf},
	issn = {0035-8711},
	journal = {Monthly Notices of the Royal Astronomical Society},
	month = {09},
	number = {3},
	pages = {3519-3538},
	title = {The Milky Way bar/bulge in proper motions: a 3D view from VIRAC and Gaia},
	url = {https://doi.org/10.1093/mnras/stz2382},
	volume = {489},
	year = {2019}}

@article{Sanders_2019,
	author = {Sanders, Jason L and Smith, Leigh and Evans, N Wyn},
	doi = {10.1093/mnras/stz1827},
	eprint = {https://academic.oup.com/mnras/article-pdf/488/4/4552/29116952/stz1827.pdf},
	issn = {0035-8711},
	journal = {Monthly Notices of the Royal Astronomical Society},
	month = {07},
	number = {4},
	pages = {4552-4564},
	title = {The pattern speed of the Milky Way bar from transverse velocities},
	url = {https://doi.org/10.1093/mnras/stz1827},
	volume = {488},
	year = {2019}}

@article{Bovy_2019,
	author = {Bovy, Jo and Leung, Henry W and Hunt, Jason A S and Mackereth, J Ted and Garc{\'\i}a-Hern{\'a}ndez, Domingo A and Roman-Lopes, Alexandre},
	doi = {10.1093/mnras/stz2891},
	eprint = {https://academic.oup.com/mnras/article-pdf/490/4/4740/30491196/stz2891.pdf},
	issn = {0035-8711},
	journal = {Monthly Notices of the Royal Astronomical Society},
	month = {10},
	number = {4},
	pages = {4740-4747},
	title = {Life in the fast lane: a direct view of the dynamics, formation, and evolution of the Milky Way's bar},
	url = {https://doi.org/10.1093/mnras/stz2891},
	volume = {490},
	year = {2019}}

@article{Pila_2015,
	author = {Pila-D{\'\i}ez, B. and de Jong, J. T. A. and Kuijken, K. and van der Burg, R. F. J. and Hoekstra, H.},
	doi = {10.1051/0004-6361/201425457},
	journal = {A\&A},
	pages = {A38},
	title = {A skewer survey of the Galactic halo from deep CFHT and INT images},
	url = {https://doi.org/10.1051/0004-6361/201425457},
	volume = 579,
	year = 2015}

@article{Faccioli_2014,
	author = {L. Faccioli and M. C. Smith and H.-B. Yuan and H.-H. Zhang and X.-W. Liu and H.-B. Zhao and J.-S. Yao},
	doi = {10.1088/0004-637X/788/2/105},
	journal = {The Astrophysical Journal},
	month = {may},
	number = {2},
	pages = {105},
	publisher = {The American Astronomical Society},
	title = {RR LYRAE IN XSTPS: THE HALO DENSITY PROFILE IN THE NORTH GALACTIC CAP},
	url = {https://dx.doi.org/10.1088/0004-637X/788/2/105},
	volume = {788},
	year = {2014}}

@article{Watkins_2009,
	author = {Watkins, L. L. and Evans, N. W. and Belokurov, V. and Smith, M. C. and Hewett, P. C. and Bramich, D. M. and Gilmore, G. F. and Irwin, M. J. and Vidrih, S. and Wyrzykowski, {\L}. and Zucker, D. B.},
	doi = {10.1111/j.1365-2966.2009.15242.x},
	eprint = {https://academic.oup.com/mnras/article-pdf/398/4/1757/3047520/mnras0398-1757.pdf},
	issn = {0035-8711},
	journal = {Monthly Notices of the Royal Astronomical Society},
	month = {09},
	number = {4},
	pages = {1757-1770},
	title = {Substructure revealed by RR Lyraes in SDSS Stripe 82},
	url = {https://doi.org/10.1111/j.1365-2966.2009.15242.x},
	volume = {398},
	year = {2009}}

@article{Deason_2011,
	author = {Deason, A. J. and Belokurov, V. and Evans, N. W.},
	doi = {10.1111/j.1365-2966.2011.19237.x},
	eprint = {https://academic.oup.com/mnras/article-pdf/416/4/2903/2980439/mnras0416-2903.pdf},
	issn = {0035-8711},
	journal = {Monthly Notices of the Royal Astronomical Society},
	month = {09},
	number = {4},
	pages = {2903-2915},
	title = {The Milky Way stellar halo out to 40 kpc: squashed, broken but smooth},
	url = {https://doi.org/10.1111/j.1365-2966.2011.19237.x},
	volume = {416},
	year = {2011}}

@article{Jeffreson_2017,
	author = {Jeffreson, S. M. R. and Sanders, J. L. and Evans, N. W. and Williams, A. A. and Gilmore, G. F. and Bayo, A. and Bragaglia, A. and Casey, A. R. and Flaccomio, E. and Franciosini, E. and Hourihane, A. and Jackson, R. J. and Jeffries, R. D. and Jofr{\'e}, P. and Koposov, S. and Lardo, C. and Lewis, J. and Magrini, L. and Morbidelli, L. and Pancino, E. and Randich, S. and Sacco, G. G. and Worley, C. C. and Zaggia, S.},
	doi = {10.1093/mnras/stx1152},
	eprint = {https://academic.oup.com/mnras/article-pdf/469/4/4740/17729287/stx1152.pdf},
	issn = {0035-8711},
	journal = {Monthly Notices of the Royal Astronomical Society},
	month = {05},
	number = {4},
	pages = {4740-4762},
	title = {The Gaia--ESO Survey: dynamical models of flattened, rotating globular clusters},
	url = {https://doi.org/10.1093/mnras/stx1152},
	volume = {469},
	year = {2017}}

@article{Athanassoula_1992,
	author = {Athanassoula, E.},
	doi = {10.1093/mnras/259.2.345},
	eprint = {https://academic.oup.com/mnras/article-pdf/259/2/345/3618968/mnras259-0345.pdf},
	issn = {0035-8711},
	journal = {Monthly Notices of the Royal Astronomical Society},
	month = {11},
	number = {2},
	pages = {345-364},
	title = {The existence and shapes of dust lanes in galactic bars},
	url = {https://doi.org/10.1093/mnras/259.2.345},
	volume = {259},
	year = {1992}}

@article{Dehnen_2000,
	author = {Walter Dehnen},
	doi = {10.1086/301226},
	journal = {The Astronomical Journal},
	month = {feb},
	number = {2},
	pages = {800},
	title = {The Effect of the Outer Lindblad Resonance of the Galactic Bar on the Local Stellar Velocity Distribution},
	url = {https://dx.doi.org/10.1086/301226},
	volume = {119},
	year = {2000}}

@article{Chirikov_1979,
	author = {Boris V Chirikov},
	doi = {https://doi.org/10.1016/0370-1573(79)90023-1},
	issn = {0370-1573},
	journal = {Physics Reports},
	number = {5},
	pages = {263-379},
	title = {A universal instability of many-dimensional oscillator systems},
	url = {https://www.sciencedirect.com/science/article/pii/0370157379900231},
	volume = {52},
	year = {1979}}

@article{Collett_1997,
	author = {Collett, J. L. and Dutta, S. N. and Evans, N. W.},
	doi = {10.1093/mnras/285.1.49},
	eprint = {https://academic.oup.com/mnras/article-pdf/285/1/49/3158361/285-1-49.pdf},
	issn = {0035-8711},
	journal = {Monthly Notices of the Royal Astronomical Society},
	month = {02},
	number = {1},
	pages = {49-68},
	title = {The capture and escape of stars},
	url = {https://doi.org/10.1093/mnras/285.1.49},
	volume = {285},
	year = {1997}}

@article{Earn_1996,
	author = {Earn, David J. D. and Lynden-Bell, D.},
	doi = {10.1093/mnras/278.2.395},
	eprint = {https://academic.oup.com/mnras/article-pdf/278/2/395/2793368/278-2-395.pdf},
	issn = {0035-8711},
	journal = {Monthly Notices of the Royal Astronomical Society},
	month = {01},
	number = {2},
	pages = {395-405},
	title = {Cooperation of orbital streams in disc galaxies},
	url = {https://doi.org/10.1093/mnras/278.2.395},
	volume = {278},
	year = {1996}}

@article{Sormani_2022,
	author = {Sormani, Mattia C and Gerhard, Ortwin and Portail, Matthieu and Vasiliev, Eugene and Clarke, Jonathan},
	doi = {10.1093/mnrasl/slac046},
	eprint = {https://academic.oup.com/mnrasl/article-pdf/514/1/L1/54615789/slac046.pdf},
	issn = {1745-3925},
	journal = {Monthly Notices of the Royal Astronomical Society: Letters},
	month = {05},
	number = {1},
	pages = {L1-L5},
	title = {The stellar mass distribution of the Milky Way's bar: an analytical model},
	url = {https://doi.org/10.1093/mnrasl/slac046},
	volume = {514},
	year = {2022}}

@article{Portail_2016,
	author = {Portail, Matthieu and Gerhard, Ortwin and Wegg, Christopher and Ness, Melissa},
	doi = {10.1093/mnras/stw2819},
	eprint = {https://academic.oup.com/mnras/article-pdf/465/2/1621/8364853/stw2819.pdf},
	issn = {0035-8711},
	journal = {Monthly Notices of the Royal Astronomical Society},
	month = {11},
	number = {2},
	pages = {1621-1644},
	title = {Dynamical modelling of the galactic bulge and bar: the Milky Way's pattern speed, stellar and dark matter mass distribution},
	url = {https://doi.org/10.1093/mnras/stw2819},
	volume = {465},
	year = {2016}}

@article{Aumer_2015,
	author = {Aumer, Michael and Sch{\"o}nrich, Ralph},
	doi = {10.1093/mnras/stv2252},
	eprint = {https://academic.oup.com/mnras/article-pdf/454/3/3166/4044588/stv2252.pdf},
	issn = {0035-8711},
	journal = {Monthly Notices of the Royal Astronomical Society},
	month = {10},
	number = {3},
	pages = {3166-3184},
	title = {Origin of the high vlos feature in the Galactic bar},
	url = {https://doi.org/10.1093/mnras/stv2252},
	volume = {454},
	year = {2015}}

@article{Eggen_1962,
	adsurl = {https://ui.adsabs.harvard.edu/abs/1962ApJ...136..748E},
	author = {{Eggen}, O.~J. and {Lynden-Bell}, D. and {Sandage}, A.~R.},
	doi = {10.1086/147433},
	journal = {\apj},
	month = nov,
	pages = {748},
	title = {{Evidence from the motions of old stars that the Galaxy collapsed.}},
	volume = {136},
	year = 1962}

@book{Binney_2008,
	adsurl = {https://ui.adsabs.harvard.edu/abs/2008gady.book.....B},
	author = {{Binney}, James and {Tremaine}, Scott},
	title = {{Galactic Dynamics: Second Edition}},
	year = 2008}

@article{Henon_1959,
	adsurl = {https://ui.adsabs.harvard.edu/abs/1959AnAp...22..126H},
	author = {{Henon}, M.},
	journal = {Annales d'Astrophysique},
	month = feb,
	pages = {126},
	title = {{L'amas isochrone: I}},
	volume = {22},
	year = 1959}

@article{Boin_2024,
	author = {Boin, T. and Di Matteo, P. and Khoperskov, S. and Fragkoudi, F. and Ghosh, S. and Combes, F. and Haywood, M. and Katz, D.},
	doi = {10.1051/0004-6361/202451486},
	issn = {1432-0746},
	journal = {Astronomy \&amp; Astrophysics},
	month = oct,
	publisher = {EDP Sciences},
	title = {The disc origin of the Milky Way bulg. The high velocity dispersion of metal-rich stars at low latitudes},
	url = {http://dx.doi.org/10.1051/0004-6361/202451486},
	year = {2024}}

@article{Debattista_2017,
	author = {Debattista, Victor P. and Ness, Melissa and Gonzalez, Oscar A. and Freeman, K. and Zoccali, Manuela and Minniti, Dante},
	doi = {10.1093/mnras/stx947},
	eprint = {https://academic.oup.com/mnras/article-pdf/469/2/1587/17417008/stx947.pdf},
	issn = {0035-8711},
	journal = {Monthly Notices of the Royal Astronomical Society},
	month = {04},
	number = {2},
	pages = {1587-1611},
	title = {Separation of stellar populations by an evolving bar: implications for the bulge of the Milky Way},
	url = {https://doi.org/10.1093/mnras/stx947},
	volume = {469},
	year = {2017}}

@article{Chiba_2021,
	author = {Chiba, Rimpei and Friske, Jennifer K S and Sch{\"o}nrich, Ralph},
	doi = {10.1093/mnras/staa3585},
	eprint = {https://academic.oup.com/mnras/article-pdf/500/4/4710/34828191/staa3585.pdf},
	issn = {0035-8711},
	journal = {Monthly Notices of the Royal Astronomical Society},
	month = {11},
	number = {4},
	pages = {4710-4729},
	title = {Resonance sweeping by a decelerating Galactic bar},
	url = {https://doi.org/10.1093/mnras/staa3585},
	volume = {500},
	year = {2020}}

@article{Davies_2022,
	author = {Davies, Elliot Y and Vasiliev, Eugene and Belokurov, Vasily and Evans, N Wyn and Dillamore, Adam M},
	doi = {10.1093/mnras/stac3581},
	eprint = {https://academic.oup.com/mnras/article-pdf/519/1/530/48302454/stac3581.pdf},
	issn = {0035-8711},
	journal = {Monthly Notices of the Royal Astronomical Society},
	month = {12},
	number = {1},
	pages = {530-547},
	title = {Ironing the folds: the phase space chevrons of a GSE-like merger as a dark matter subhalo detector},
	url = {https://doi.org/10.1093/mnras/stac3581},
	volume = {519},
	year = {2022}}

@article{Davies_2023,
	author = {Davies, Elliot Y and Dillamore, Adam M and Vasiliev, Eugene and Belokurov, Vasily},
	doi = {10.1093/mnrasl/slad017},
	eprint = {https://academic.oup.com/mnrasl/article-pdf/521/1/L24/56493958/slad017.pdf},
	issn = {1745-3925},
	journal = {Monthly Notices of the Royal Astronomical Society: Letters},
	month = {02},
	number = {1},
	pages = {L24-L28},
	title = {Accelerated phase-mixing in the stellar halo due to a rotating bar},
	url = {https://doi.org/10.1093/mnrasl/slad017},
	volume = {521},
	year = {2023}}

@article{Navarro_1997,
	author = {Julio F. Navarro and Carlos S. Frenk and Simon D. M. White},
	doi = {10.1086/304888},
	journal = {The Astrophysical Journal},
	month = {dec},
	number = {2},
	pages = {493},
	title = {A Universal Density Profile from Hierarchical Clustering},
	url = {https://dx.doi.org/10.1086/304888},
	volume = {490},
	year = {1997}}

@article{Toomre_1964,
	adsurl = {https://ui.adsabs.harvard.edu/abs/1964ApJ...139.1217T},
	author = {{Toomre}, A.},
	doi = {10.1086/147861},
	journal = {\apj},
	month = may,
	pages = {1217-1238},
	title = {{On the gravitational stability of a disk of stars.}},
	volume = {139},
	year = 1964}

@article{Donlon_2023,
	author = {Thomas Donlon and Heidi Jo Newberg},
	doi = {10.3847/1538-4357/acb150},
	journal = {The Astrophysical Journal},
	month = {feb},
	number = {2},
	pages = {169},
	publisher = {The American Astronomical Society},
	title = {A Swing of the Pendulum: The Chemodynamics of the Local Stellar Halo Indicate Contributions from Several Radial Merger Events},
	url = {https://dx.doi.org/10.3847/1538-4357/acb150},
	volume = {944},
	year = {2023}}

@article{Price-Whelan_2018,
	author = {{Astropy Collaboration} and {Price-Whelan}, A.~M. and {Sip{\H{o}}cz}, B.~M. and {G{\"u}nther}, H.~M. and {Lim}, P.~L. and {Crawford}, S.~M. and {Conseil}, S. and {Shupe}, D.~L. and {Craig}, M.~W. and {Dencheva}, N. and {Ginsburg}, A. and {Vand erPlas}, J.~T. and {Bradley}, L.~D. and {P{\'e}rez-Su{\'a}rez}, D. and {de Val-Borro}, M. and {Aldcroft}, T.~L. and {Cruz}, K.~L. and {Robitaille}, T.~P. and {Tollerud}, E.~J. and {Ardelean}, C. and {Babej}, T. and {Bach}, Y.~P. and {Bachetti}, M. and {Bakanov}, A.~V. and {Bamford}, S.~P. and {Barentsen}, G. and {Barmby}, P. and {Baumbach}, A. and {Berry}, K.~L. and {Biscani}, F. and {Boquien}, M. and {Bostroem}, K.~A. and {Bouma}, L.~G. and {Brammer}, G.~B. and {Bray}, E.~M. and {Breytenbach}, H. and {Buddelmeijer}, H. and {Burke}, D.~J. and {Calderone}, G. and {Cano Rodr{\'\i}guez}, J.~L. and {Cara}, M. and {Cardoso}, J.~V.~M. and {Cheedella}, S. and {Copin}, Y. and {Corrales}, L. and {Crichton}, D. and {D'Avella}, D. and {Deil}, C. and {Depagne}, {\'E}. and {Dietrich}, J.~P. and {Donath}, A. and {Droettboom}, M. and {Earl}, N. and {Erben}, T. and {Fabbro}, S. and {Ferreira}, L.~A. and {Finethy}, T. and {Fox}, R.~T. and {Garrison}, L.~H. and {Gibbons}, S.~L.~J. and {Goldstein}, D.~A. and {Gommers}, R. and {Greco}, J.~P. and {Greenfield}, P. and {Groener}, A.~M. and {Grollier}, F. and {Hagen}, A. and {Hirst}, P. and {Homeier}, D. and {Horton}, A.~J. and {Hosseinzadeh}, G. and {Hu}, L. and {Hunkeler}, J.~S. and {Ivezi{\'c}}, {\v{Z}}. and {Jain}, A. and {Jenness}, T. and {Kanarek}, G. and {Kendrew}, S. and {Kern}, N.~S. and {Kerzendorf}, W.~E. and {Khvalko}, A. and {King}, J. and {Kirkby}, D. and {Kulkarni}, A.~M. and {Kumar}, A. and {Lee}, A. and {Lenz}, D. and {Littlefair}, S.~P. and {Ma}, Z. and {Macleod}, D.~M. and {Mastropietro}, M. and {McCully}, C. and {Montagnac}, S. and {Morris}, B.~M. and {Mueller}, M. and {Mumford}, S.~J. and {Muna}, D. and {Murphy}, N.~A. and {Nelson}, S. and {Nguyen}, G.~H. and {Ninan}, J.~P. and {N{\"o}the}, M. and {Ogaz}, S. and {Oh}, S. and {Parejko}, J.~K. and {Parley}, N. and {Pascual}, S. and {Patil}, R. and {Patil}, A.~A. and {Plunkett}, A.~L. and {Prochaska}, J.~X. and {Rastogi}, T. and {Reddy Janga}, V. and {Sabater}, J. and {Sakurikar}, P. and {Seifert}, M. and {Sherbert}, L.~E. and {Sherwood-Taylor}, H. and {Shih}, A.~Y. and {Sick}, J. and {Silbiger}, M.~T. and {Singanamalla}, S. and {Singer}, L.~P. and {Sladen}, P.~H. and {Sooley}, K.~A. and {Sornarajah}, S. and {Streicher}, O. and {Teuben}, P. and {Thomas}, S.~W. and {Tremblay}, G.~R. and {Turner}, J.~E.~H. and {Terr{\'o}n}, V. and {van Kerkwijk}, M.~H. and {de la Vega}, A. and {Watkins}, L.~L. and {Weaver}, B.~A. and {Whitmore}, J.~B. and {Woillez}, J. and {Zabalza}, V. and {Astropy Contributors}},
	doi = {10.3847/1538-3881/aabc4f},
	journal = {The Astronomical Journal},
	month = {aug},
	number = {3},
	pages = {123},
	publisher = {The American Astronomical Society},
	title = {The Astropy Project: Building an Open-science Project and Status of the v2.0 Core Package*},
	url = {https://dx.doi.org/10.3847/1538-3881/aabc4f},
	volume = {156},
	year = {2018}}

@article{Nissen_2010,
	author = {Nissen, P. E. and Schuster, W. J.},
	doi = {10.1051/0004-6361/200913877},
	journal = {A\&A},
	pages = {L10},
	title = {Two distinct halo populations in the solar neighborhood ****** - Evidence from stellar abundance ratios and kinematics},
	url = {https://doi.org/10.1051/0004-6361/200913877},
	volume = 511,
	year = 2010}

@article{Meza_2005,
	author = {Meza, Andr{\'e}s and Navarro, Julio F. and Abadi, Mario G. and Steinmetz, Matthias},
	doi = {10.1111/j.1365-2966.2005.08869.x},
	eprint = {https://academic.oup.com/mnras/article-pdf/359/1/93/6002268/359-1-93.pdf},
	issn = {0035-8711},
	journal = {Monthly Notices of the Royal Astronomical Society},
	month = {05},
	number = {1},
	pages = {93-103},
	title = {Accretion relics in the solar neighbourhood: debris from ωCen's parent galaxy},
	url = {https://doi.org/10.1111/j.1365-2966.2005.08869.x},
	volume = {359},
	year = {2005}}

@article{Myeong_2022,
	author = {G. C. Myeong and Vasily Belokurov and David S. Aguado and N. Wyn Evans and Nelson Caldwell and James Bradley},
	doi = {10.3847/1538-4357/ac8d68},
	journal = {The Astrophysical Journal},
	month = {oct},
	number = {1},
	pages = {21},
	publisher = {The American Astronomical Society},
	title = {Milky Way's Eccentric Constituents with Gaia, APOGEE, and GALAH},
	url = {https://dx.doi.org/10.3847/1538-4357/ac8d68},
	volume = {938},
	year = {2022}}

@misc{conroy_2024,
	archiveprefix = {arXiv},
	author = {Charlie Conroy and David H. Weinberg and Rohan P. Naidu and Tobias Buck and James W. Johnson and Phillip Cargile and Ana Bonaca and Nelson Caldwell and Vedant Chandra and Jiwon Jesse Han and Benjamin D. Johnson and Joshua S. Speagle and Yuan-Sen Ting and Turner Woody and Dennis Zaritsky},
	eprint = {2204.02989},
	primaryclass = {astro-ph.GA},
	title = {Birth of the Galactic Disk Revealed by the H3 Survey},
	url = {https://arxiv.org/abs/2204.02989},
	year = {2024}}

@article{Belokurov_2022b,
	author = {Belokurov, Vasily and Kravtsov, Andrey},
	doi = {10.1093/mnras/stac1267},
	eprint = {https://academic.oup.com/mnras/article-pdf/514/1/689/43985439/stac1267.pdf},
	issn = {0035-8711},
	journal = {Monthly Notices of the Royal Astronomical Society},
	month = {05},
	number = {1},
	pages = {689-714},
	title = {From dawn till disc: Milky Way's turbulent youth revealed by the APOGEE+Gaia data},
	url = {https://doi.org/10.1093/mnras/stac1267},
	volume = {514},
	year = {2022}}

@article{Belokurov_2020,
	author = {Belokurov, Vasily and Sanders, Jason L and Fattahi, Azadeh and Smith, Martin C and Deason, Alis J and Evans, N Wyn and Grand, Robert J J},
	doi = {10.1093/mnras/staa876},
	eprint = {https://academic.oup.com/mnras/article-pdf/494/3/3880/33148239/staa876.pdf},
	issn = {0035-8711},
	journal = {Monthly Notices of the Royal Astronomical Society},
	month = {04},
	number = {3},
	pages = {3880-3898},
	title = {The biggest splash},
	url = {https://doi.org/10.1093/mnras/staa876},
	volume = {494},
	year = {2020}}

@article{Liao_2024,
	author = {Xiaojie Liao and Zhao-Yu Li and Iulia Simion and Juntai Shen and Robert Grand and Francesca Fragkoudi and Federico Marinacci},
	doi = {10.3847/1538-4357/ad38ba},
	journal = {The Astrophysical Journal},
	month = {may},
	number = {1},
	pages = {5},
	publisher = {The American Astronomical Society},
	title = {Insights into the Galactic Bulge Chemodynamical Properties from Gaia Data Release 3},
	url = {https://dx.doi.org/10.3847/1538-4357/ad38ba},
	volume = {967},
	year = {2024}}

@article{Gallart_2019,
	author = {Gallart, Carme and Bernard, Edouard J. and Brook, Chris B. and Ruiz-Lara, Tom{\'a}s and Cassisi, Santi and Hill, Vanessa and Monelli, Matteo},
	date = {2019/10/01},
	doi = {10.1038/s41550-019-0829-5},
	id = {Gallart2019},
	isbn = {2397-3366},
	journal = {Nature Astronomy},
	number = {10},
	pages = {932--939},
	title = {Uncovering the birth of the Milky Way through accurate stellar ages with Gaia},
	url = {https://doi.org/10.1038/s41550-019-0829-5},
	volume = {3},
	year = {2019}}

@article{DiMatteo_2019,
	author = {Di Matteo, P. and Haywood, M. and Lehnert, M. D. and Katz, D. and Khoperskov, S. and Snaith, O. N. and G{\'o}mez, A. and Robichon, N.},
	doi = {10.1051/0004-6361/201834929},
	journal = {A\&A},
	pages = {A4},
	title = {The Milky Way has no in-situ halo other than the heated thick disc - Composition of the stellar halo and age-dating the last significant merger with Gaia DR2 and APOGEE},
	url = {https://doi.org/10.1051/0004-6361/201834929},
	volume = 632,
	year = 2019}

@article{Bonaca_2017,
	author = {Ana Bonaca and Charlie Conroy and Andrew Wetzel and Philip F. Hopkins and Du{\v s}an Kere{\v s}},
	doi = {10.3847/1538-4357/aa7d0c},
	journal = {The Astrophysical Journal},
	month = {aug},
	number = {2},
	pages = {101},
	publisher = {The American Astronomical Society},
	title = {Gaia Reveals a Metal-rich, in situ Component of the Local Stellar Halo},
	url = {https://dx.doi.org/10.3847/1538-4357/aa7d0c},
	volume = {845},
	year = {2017}}

@article{Brook_2003,
	author = {Chris B. Brook and Daisuke Kawata and Brad K. Gibson and Chris Flynn},
	doi = {10.1086/374306},
	journal = {The Astrophysical Journal},
	month = {feb},
	number = {2},
	pages = {L125},
	title = {Galactic Halo Stars in Phase Space: A Hint of Satellite Accretion?},
	url = {https://dx.doi.org/10.1086/374306},
	volume = {585},
	year = {2002}}

@article{Helmi_2020,
	author = {Helmi, Amina},
	doi = {https://doi.org/10.1146/annurev-astro-032620-021917},
	issn = {1545-4282},
	journal = {Annual Review of Astronomy and Astrophysics},
	number = {Volume 58, 2020},
	pages = {205-256},
	publisher = {Annual Reviews},
	title = {Streams, Substructures, and the Early History of the Milky Way},
	type = {Journal Article},
	url = {https://www.annualreviews.org/content/journals/10.1146/annurev-astro-032620-021917},
	volume = {58},
	year = {2020}}

@article{Springel_2021,
	author = {Springel, Volker and Pakmor, R{\"u}diger and Zier, Oliver and Reinecke, Martin},
	doi = {10.1093/mnras/stab1855},
	eprint = {https://academic.oup.com/mnras/article-pdf/506/2/2871/39271725/stab1855.pdf},
	issn = {0035-8711},
	journal = {Monthly Notices of the Royal Astronomical Society},
	month = {07},
	number = {2},
	pages = {2871-2949},
	title = {Simulating cosmic structure formation with the gadget-4 code},
	url = {https://doi.org/10.1093/mnras/stab1855},
	volume = {506},
	year = {2021}}

@article{Vasiliev_2018,
	author = {Vasiliev, Eugene},
	doi = {10.1093/mnras/sty2672},
	eprint = {https://academic.oup.com/mnras/article-pdf/482/2/1525/26288818/sty2672.pdf},
	issn = {0035-8711},
	journal = {Monthly Notices of the Royal Astronomical Society},
	month = {10},
	number = {2},
	pages = {1525-1544},
	title = {AGAMA: action-based galaxy modelling architecture},
	url = {https://doi.org/10.1093/mnras/sty2672},
	volume = {482},
	year = {2018}}

@article{Naidu_2021,
	author = {Rohan P. Naidu and Charlie Conroy and Ana Bonaca and Dennis Zaritsky and Rainer Weinberger and Yuan-Sen Ting and Nelson Caldwell and Sandro Tacchella and Jiwon Jesse Han and Joshua S. Speagle and Phillip A. Cargile},
	doi = {10.3847/1538-4357/ac2d2d},
	journal = {The Astrophysical Journal},
	month = {dec},
	number = {1},
	pages = {92},
	publisher = {The American Astronomical Society},
	title = {Reconstructing the Last Major Merger of the Milky Way with the H3 Survey},
	url = {https://dx.doi.org/10.3847/1538-4357/ac2d2d},
	volume = {923},
	year = {2021}}

@article{Dillamore_2023,
	author = {Dillamore, Adam M and Belokurov, Vasily and Evans, N Wyn and Davies, Elliot Y},
	doi = {10.1093/mnras/stad2136},
	eprint = {https://academic.oup.com/mnras/article-pdf/524/3/3596/56261286/stad2136.pdf},
	issn = {0035-8711},
	journal = {Monthly Notices of the Royal Astronomical Society},
	month = {07},
	number = {3},
	pages = {3596-3608},
	title = {Stellar halo substructure generated by bar resonances},
	url = {https://doi.org/10.1093/mnras/stad2136},
	volume = {524},
	year = {2023}}

@article{Quinn_1984,
	adsurl = {https://ui.adsabs.harvard.edu/abs/1984ApJ...279..596Q},
	author = {{Quinn}, P.~J.},
	doi = {10.1086/161924},
	journal = {\apj},
	month = apr,
	pages = {596-609},
	title = {{On the formation and dynamics of shells around elliptical galaxies.}},
	volume = {279},
	year = 1984}

@article{Donlon_2024,
	author = {Donlon, Thomas and Newberg, Heidi Jo and Sanderson, Robyn and Bregou, Emily and Horta, Danny and Arora, Arpit and Panithanpaisal, Nondh},
	doi = {10.1093/mnras/stae1264},
	eprint = {https://academic.oup.com/mnras/article-pdf/531/1/1422/57829528/stae1264.pdf},
	issn = {0035-8711},
	journal = {Monthly Notices of the Royal Astronomical Society},
	month = {05},
	number = {1},
	pages = {1422-1439},
	title = {The debris of the `last major merger' is dynamically young},
	url = {https://doi.org/10.1093/mnras/stae1264},
	volume = {531},
	year = {2024}}

@article{Hunt_2023,
	author = {Hunt, Jason A S and Price-Whelan, Adrian M and Johnston, Kathryn V and McClure, Rachel L and Filion, Carrie and Cassese, Ben and Horta, Danny},
	doi = {10.1093/mnras/stad3918},
	eprint = {https://academic.oup.com/mnras/article-pdf/527/4/11393/55143120/stad3918.pdf},
	issn = {0035-8711},
	journal = {Monthly Notices of the Royal Astronomical Society},
	month = {12},
	number = {4},
	pages = {11393-11403},
	title = {Radial phase spirals in the Solar neighbourhood},
	url = {https://doi.org/10.1093/mnras/stad3918},
	volume = {527},
	year = {2023}}

@article{Dillamore_2024,
	author = {Dillamore, Adam M and Belokurov, Vasily and Evans, N Wyn},
	doi = {10.1093/mnras/stae1789},
	eprint = {https://academic.oup.com/mnras/article-pdf/532/4/4389/58713320/stae1789.pdf},
	issn = {0035-8711},
	journal = {Monthly Notices of the Royal Astronomical Society},
	month = {07},
	number = {4},
	pages = {4389-4407},
	title = {Radial halo substructure in harmony with the Galactic bar},
	url = {https://doi.org/10.1093/mnras/stae1789},
	volume = {532},
	year = {2024}}

@article{WR_1978,
	author = {White, S. D. M. and Rees, M. J.},
	doi = {10.1093/mnras/183.3.341},
	eprint = {https://academic.oup.com/mnras/article-pdf/183/3/341/2943374/mnras183-0341.pdf},
	issn = {0035-8711},
	journal = {Monthly Notices of the Royal Astronomical Society},
	month = {07},
	number = {3},
	pages = {341-358},
	title = {{Core condensation in heavy halos: a two-stage theory for galaxy formation and clustering}},
	url = {https://doi.org/10.1093/mnras/183.3.341},
	volume = {183},
	year = {1978}}

@article{Belokurov_2018b,
	author = {Belokurov, V and Erkal, D and Evans, N W and Koposov, S E and Deason, A J},
	doi = {10.1093/mnras/sty982},
	eprint = {https://academic.oup.com/mnras/article-pdf/478/1/611/25005885/sty982.pdf},
	issn = {0035-8711},
	journal = {Monthly Notices of the Royal Astronomical Society},
	month = {06},
	number = {1},
	pages = {611-619},
	title = {{Co-formation of the disc and the stellar halo★}},
	url = {https://doi.org/10.1093/mnras/sty982},
	volume = {478},
	year = {2018}}

@article{Helmi_2018,
	author = {Helmi, Amina and Babusiaux, Carine and Koppelman, Helmer H and Massari, Davide and Veljanoski, Jovan and Brown, Anthony G A},
	doi = {10.1038/s41586-018-0625-x},
	journal = {Nature},
	month = nov,
	number = 7729,
	pages = {85--88},
	title = {The merger that led to the formation of the Milky Way's inner stellar halo and thick disk},
	url = {https://doi.org/10.1038/s41586-018-0625-x},
	volume = 563,
	year = 2018}

@article{Katz_2023,
	author = {Katz, D. and Sartoretti, P. and Guerrier, A. and Panuzzo, P. and Seabroke, G. M. and Th{\'e}venin, F. and Cropper, M. and Benson, K. and Blomme, R. and Haigron, R. and Marchal, O. and Smith, M. and Baker, S. and Chemin, L. and Damerdji, Y. and David, M. and Dolding, C. and Fr{\'e}mat, Y. and Gosset, E. and Jan{\ss}en, K. and Jasniewicz, G. and Lobel, A. and Plum, G. and Samaras, N. and Snaith, O. and Soubiran, C. and Vanel, O. and Zwitter, T. and Antoja, T. and Arenou, F. and Babusiaux, C. and Brouillet, N. and Caffau, E. and Di Matteo, P. and Fabre, C. and Fabricius, C. and Fragkoudi, F. and Haywood, M. and Huckle, H. E. and Hottier, C. and Lasne, Y. and Leclerc, N. and Mastrobuono-Battisti, A. and Royer, F. and Teyssier, D. and Zorec, J. and Crifo, F. and Jean-Antoine Piccolo, A. and Turon, C. and Viala, Y.},
	doi = {10.1051/0004-6361/202244220},
	journal = {A\&A},
	pages = {A5},
	title = {Gaia Data Release 3 - Properties and validation of the radial velocities},
	url = {https://doi.org/10.1051/0004-6361/202244220},
	volume = 674,
	year = 2023}

@article{Wegg_2015,
	author = {Wegg, Christopher and Gerhard, Ortwin and Portail, Matthieu},
	doi = {10.1093/mnras/stv745},
	eprint = {https://academic.oup.com/mnras/article-pdf/450/4/4050/5766721/stv745.pdf},
	issn = {0035-8711},
	journal = {Monthly Notices of the Royal Astronomical Society},
	month = {05},
	number = {4},
	pages = {4050-4069},
	title = {The structure of the Milky Way's bar outside the bulge},
	url = {https://doi.org/10.1093/mnras/stv745},
	volume = {450},
	year = {2015}}

@article{Drimmel_2018,
	author = {Ronald Drimmel and Eloisa Poggio},
	doi = {10.3847/2515-5172/aaef8b},
	journal = {Research Notes of the {AAS}},
	month = {nov},
	number = {4},
	pages = {210},
	publisher = {American Astronomical Society},
	title = {On the Solar Velocity},
	url = {https://doi.org/10.3847/2515-5172/aaef8b},
	volume = {2},
	year = 2018}

@article{Reid_2004,
	author = {M. J. Reid and A. Brunthaler},
	doi = {10.1086/424960},
	journal = {The Astrophysical Journal},
	month = {dec},
	number = {2},
	pages = {872},
	title = {The Proper Motion of Sagittarius A*. II. The Mass of Sagittarius A*},
	url = {https://dx.doi.org/10.1086/424960},
	volume = {616},
	year = {2004}}

@article{Bennett_2018,
	author = {Bennett, Morgan and Bovy, Jo},
	doi = {10.1093/mnras/sty2813},
	eprint = {https://academic.oup.com/mnras/article-pdf/482/1/1417/26492855/sty2813.pdf},
	issn = {0035-8711},
	journal = {Monthly Notices of the Royal Astronomical Society},
	month = {10},
	number = {1},
	pages = {1417-1425},
	title = {{Vertical waves in the solar neighbourhood in Gaia DR2}},
	url = {https://doi.org/10.1093/mnras/sty2813},
	volume = {482},
	year = {2018}}

@article{2018Gravity,
	adsurl = {https://ui.adsabs.harvard.edu/abs/2018A&A...618L..10G},
	archiveprefix = {arXiv},
	author = {{GRAVITY Collaboration} and {Abuter}, R. and {Amorim}, A. and {Baub{\"o}ck}, M. and {Berger}, J.~P. and {Bonnet}, H. and {Brandner}, W. and {Cl{\'e}net}, Y. and {Coud{\'e} Du Foresto}, V. and {de Zeeuw}, P.~T. and {Deen}, C. and {Dexter}, J. and {Duvert}, G. and {Eckart}, A. and {Eisenhauer}, F. and {F{\"o}rster Schreiber}, N.~M. and {Garcia}, P. and {Gao}, F. and {Gendron}, E. and {Genzel}, R. and {Gillessen}, S. and {Guajardo}, P. and {Habibi}, M. and {Haubois}, X. and {Henning}, Th. and {Hippler}, S. and {Horrobin}, M. and {Huber}, A. and {Jim{\'e}nez-Rosales}, A. and {Jocou}, L. and {Kervella}, P. and {Lacour}, S. and {Lapeyr{\`e}re}, V. and {Lazareff}, B. and {Le Bouquin}, J. -B. and {L{\'e}na}, P. and {Lippa}, M. and {Ott}, T. and {Panduro}, J. and {Paumard}, T. and {Perraut}, K. and {Perrin}, G. and {Pfuhl}, O. and {Plewa}, P.~M. and {Rabien}, S. and {Rodr{\'\i}guez-Coira}, G. and {Rousset}, G. and {Sternberg}, A. and {Straub}, O. and {Straubmeier}, C. and {Sturm}, E. and {Tacconi}, L.~J. and {Vincent}, F. and {von Fellenberg}, S. and {Waisberg}, I. and {Widmann}, F. and {Wieprecht}, E. and {Wiezorrek}, E. and {Woillez}, J. and {Yazici}, S.},
	doi = {10.1051/0004-6361/201834294},
	eid = {L10},
	eprint = {1810.12641},
	journal = {\aap},
	month = oct,
	pages = {L10},
	primaryclass = {astro-ph.GA},
	title = {{Detection of orbital motions near the last stable circular orbit of the massive black hole SgrA*}},
	volume = {618},
	year = 2018}

@article{GaiaDR3,
	author = {{Gaia Collaboration} and {Vallenari, A.} and {Brown, A. G. A.} and {Prusti, T.} and {de Bruijne, J. H. J.} and {Arenou, F.} and {Babusiaux, C.} and {Biermann, M.} and {Creevey, O. L.} and {Ducourant, C.} and {Evans, D. W.} and {Eyer, L.} and {Guerra, R.} and {Hutton, A.} and {Jordi, C.} and {Klioner, S. A.} and {Lammers, U. L.} and {Lindegren, L.} and {Luri, X.} and {Mignard, F.} and {Panem, C.} and {Pourbaix, D.} and {Randich, S.} and {Sartoretti, P.} and {Soubiran, C.} and {Tanga, P.} and {Walton, N. A.} and {Bailer-Jones, C. A. L.} and {Bastian, U.} and {Drimmel, R.} and {Jansen, F.} and {Katz, D.} and {Lattanzi, M. G.} and {van Leeuwen, F.} and {Bakker, J.} and {Cacciari, C.} and {Casta{\~n}eda, J.} and {De Angeli, F.} and {Fabricius, C.} and {Fouesneau, M.} and {Fr{\'e}mat, Y.} and {Galluccio, L.} and {Guerrier, A.} and {Heiter, U.} and {Masana, E.} and {Messineo, R.} and {Mowlavi, N.} and {Nicolas, C.} and {Nienartowicz, K.} and {Pailler, F.} and {Panuzzo, P.} and {Riclet, F.} and {Roux, W.} and {Seabroke, G. M.} and {Sordo, R.} and {Th{\'e}venin, F.} and {Gracia-Abril, G.} and {Portell, J.} and {Teyssier, D.} and {Altmann, M.} and {Andrae, R.} and {Audard, M.} and {Bellas-Velidis, I.} and {Benson, K.} and {Berthier, J.} and {Blomme, R.} and {Burgess, P. W.} and {Busonero, D.} and {Busso, G.} and {C{\'a}novas, H.} and {Carry, B.} and {Cellino, A.} and {Cheek, N.} and {Clementini, G.} and {Damerdji, Y.} and {Davidson, M.} and {de Teodoro, P.} and {Nu{\~n}ez Campos, M.} and {Delchambre, L.} and {Dell'Oro, A.} and {Esquej, P.} and {Fern{\'a}ndez-Hern{\'a}ndez, J.} and {Fraile, E.} and {Garabato, D.} and {Garc{\'\i}a-Lario, P.} and {Gosset, E.} and {Haigron, R.} and {Halbwachs, J.-L.} and {Hambly, N. C.} and {Harrison, D. L.} and {Hern{\'a}ndez, J.} and {Hestroffer, D.} and {Hodgkin, S. T.} and {Holl, B.} and {Jan{\ss}en, K.} and {Jevardat de Fombelle, G.} and {Jordan, S.} and {Krone-Martins, A.} and {Lanzafame, A. C.} and {L{\"o}ffler, W.} and {Marchal, O.} and {Marrese, P. M.} and {Moitinho, A.} and {Muinonen, K.} and {Osborne, P.} and {Pancino, E.} and {Pauwels, T.} and {Recio-Blanco, A.} and {Reyl{\'e}, C.} and {Riello, M.} and {Rimoldini, L.} and {Roegiers, T.} and {Rybizki, J.} and {Sarro, L. M.} and {Siopis, C.} and {Smith, M.} and {Sozzetti, A.} and {Utrilla, E.} and {van Leeuwen, M.} and {Abbas, U.} and {{\'A}brah{\'a}m, P.} and {Abreu Aramburu, A.} and {Aerts, C.} and {Aguado, J. J.} and {Ajaj, M.} and {Aldea-Montero, F.} and {Altavilla, G.} and {{\'A}lvarez, M. A.} and {Alves, J.} and {Anders, F.} and {Anderson, R. I.} and {Anglada Varela, E.} and {Antoja, T.} and {Baines, D.} and {Baker, S. G.} and {Balaguer-N{\'u}{\~n}ez, L.} and {Balbinot, E.} and {Balog, Z.} and {Barache, C.} and {Barbato, D.} and {Barros, M.} and {Barstow, M. A.} and {Bartolom{\'e}, S.} and {Bassilana, J.-L.} and {Bauchet, N.} and {Becciani, U.} and {Bellazzini, M.} and {Berihuete, A.} and {Bernet, M.} and {Bertone, S.} and {Bianchi, L.} and {Binnenfeld, A.} and {Blanco-Cuaresma, S.} and {Blazere, A.} and {Boch, T.} and {Bombrun, A.} and {Bossini, D.} and {Bouquillon, S.} and {Bragaglia, A.} and {Bramante, L.} and {Breedt, E.} and {Bressan, A.} and {Brouillet, N.} and {Brugaletta, E.} and {Bucciarelli, B.} and {Burlacu, A.} and {Butkevich, A. G.} and {Buzzi, R.} and {Caffau, E.} and {Cancelliere, R.} and {Cantat-Gaudin, T.} and {Carballo, R.} and {Carlucci, T.} and {Carnerero, M. I.} and {Carrasco, J. M.} and {Casamiquela, L.} and {Castellani, M.} and {Castro-Ginard, A.} and {Chaoul, L.} and {Charlot, P.} and {Chemin, L.} and {Chiaramida, V.} and {Chiavassa, A.} and {Chornay, N.} and {Comoretto, G.} and {Contursi, G.} and {Cooper, W. J.} and {Cornez, T.} and {Cowell, S.} and {Crifo, F.} and {Cropper, M.} and {Crosta, M.} and {Crowley, C.} and {Dafonte, C.} and {Dapergolas, A.} and {David, M.} and {David, P.} and {de Laverny, P.} and {De Luise, F.} and {De March, R.} and {De Ridder, J.} and {de Souza, R.} and {de Torres, A.} and {del Peloso, E. F.} and {del Pozo, E.} and {Delbo, M.} and {Delgado, A.} and {Delisle, J.-B.} and {Demouchy, C.} and {Dharmawardena, T. E.} and {Di Matteo, P.} and {Diakite, S.} and {Diener, C.} and {Distefano, E.} and {Dolding, C.} and {Edvardsson, B.} and {Enke, H.} and {Fabre, C.} and {Fabrizio, M.} and {Faigler, S.} and {Fedorets, G.} and {Fernique, P.} and {Fienga, A.} and {Figueras, F.} and {Fournier, Y.} and {Fouron, C.} and {Fragkoudi, F.} and {Gai, M.} and {Garcia-Gutierrez, A.} and {Garcia-Reinaldos, M.} and {Garc{\'\i}a-Torres, M.} and {Garofalo, A.} and {Gavel, A.} and {Gavras, P.} and {Gerlach, E.} and {Geyer, R.} and {Giacobbe, P.} and {Gilmore, G.} and {Girona, S.} and {Giuffrida, G.} and {Gomel, R.} and {Gomez, A.} and {Gonz{\'a}lez-N{\'u}{\~n}ez, J.} and {Gonz{\'a}lez-Santamar{\'\i}a, I.} and {Gonz{\'a}lez-Vidal, J. J.} and {Granvik, M.} and {Guillout, P.} and {Guiraud, J.} and {Guti{\'e}rrez-S{\'a}nchez, R.} and {Guy, L. P.} and {Hatzidimitriou, D.} and {Hauser, M.} and {Haywood, M.} and {Helmer, A.} and {Helmi, A.} and {Sarmiento, M. H.} and {Hidalgo, S. L.} and {Hilger, T.} and {H{\l}adczuk, N.} and {Hobbs, D.} and {Holland, G.} and {Huckle, H. E.} and {Jardine, K.} and {Jasniewicz, G.} and {Jean-Antoine Piccolo, A.} and {Jim{\'e}nez-Arranz, {\'O}.} and {Jorissen, A.} and {Juaristi Campillo, J.} and {Julbe, F.} and {Karbevska, L.} and {Kervella, P.} and {Khanna, S.} and {Kontizas, M.} and {Kordopatis, G.} and {Korn, A. J.} and {K{\'o}sp{\'a}l, {\'A}} and {Kostrzewa-Rutkowska, Z.} and {Kruszy{\'n}ska, K.} and {Kun, M.} and {Laizeau, P.} and {Lambert, S.} and {Lanza, A. F.} and {Lasne, Y.} and {Le Campion, J.-F.} and {Lebreton, Y.} and {Lebzelter, T.} and {Leccia, S.} and {Leclerc, N.} and {Lecoeur-Taibi, I.} and {Liao, S.} and {Licata, E. L.} and {Lindstr{\o}m, H. E. P.} and {Lister, T. A.} and {Livanou, E.} and {Lobel, A.} and {Lorca, A.} and {Loup, C.} and {Madrero Pardo, P.} and {Magdaleno Romeo, A.} and {Managau, S.} and {Mann, R. G.} and {Manteiga, M.} and {Marchant, J. M.} and {Marconi, M.} and {Marcos, J.} and {Marcos Santos, M. M. S.} and {Mar{\'\i}n Pina, D.} and {Marinoni, S.} and {Marocco, F.} and {Marshall, D. J.} and {Martin Polo, L.} and {Mart{\'\i}n-Fleitas, J. M.} and {Marton, G.} and {Mary, N.} and {Masip, A.} and {Massari, D.} and {Mastrobuono-Battisti, A.} and {Mazeh, T.} and {McMillan, P. J.} and {Messina, S.} and {Michalik, D.} and {Millar, N. R.} and {Mints, A.} and {Molina, D.} and {Molinaro, R.} and {Moln{\'a}r, L.} and {Monari, G.} and {Mongui{\'o}, M.} and {Montegriffo, P.} and {Montero, A.} and {Mor, R.} and {Mora, A.} and {Morbidelli, R.} and {Morel, T.} and {Morris, D.} and {Muraveva, T.} and {Murphy, C. P.} and {Musella, I.} and {Nagy, Z.} and {Noval, L.} and {Oca{\~n}a, F.} and {Ogden, A.} and {Ordenovic, C.} and {Osinde, J. O.} and {Pagani, C.} and {Pagano, I.} and {Palaversa, L.} and {Palicio, P. A.} and {Pallas-Quintela, L.} and {Panahi, A.} and {Payne-Wardenaar, S.} and {Pe{\~n}alosa Esteller, X.} and {Penttil{\"a}, A.} and {Pichon, B.} and {Piersimoni, A. M.} and {Pineau, F.-X.} and {Plachy, E.} and {Plum, G.} and {Poggio, E.} and {Pr{\v s}a, A.} and {Pulone, L.} and {Racero, E.} and {Ragaini, S.} and {Rainer, M.} and {Raiteri, C. M.} and {Rambaux, N.} and {Ramos, P.} and {Ramos-Lerate, M.} and {Re Fiorentin, P.} and {Regibo, S.} and {Richards, P. J.} and {Rios Diaz, C.} and {Ripepi, V.} and {Riva, A.} and {Rix, H.-W.} and {Rixon, G.} and {Robichon, N.} and {Robin, A. C.} and {Robin, C.} and {Roelens, M.} and {Rogues, H. R. O.} and {Rohrbasser, L.} and {Romero-G{\'o}mez, M.} and {Rowell, N.} and {Royer, F.} and {Ruz Mieres, D.} and {Rybicki, K. A.} and {Sadowski, G.} and {S{\'a}ez N{\'u}{\~n}ez, A.} and {Sagrist{\`a} Sell{\'e}s, A.} and {Sahlmann, J.} and {Salguero, E.} and {Samaras, N.} and {Sanchez Gimenez, V.} and {Sanna, N.} and {Santove{\~n}a, R.} and {Sarasso, M.} and {Schultheis, M.} and {Sciacca, E.} and {Segol, M.} and {Segovia, J. C.} and {S{\'e}gransan, D.} and {Semeux, D.} and {Shahaf, S.} and {Siddiqui, H. I.} and {Siebert, A.} and {Siltala, L.} and {Silvelo, A.} and {Slezak, E.} and {Slezak, I.} and {Smart, R. L.} and {Snaith, O. N.} and {Solano, E.} and {Solitro, F.} and {Souami, D.} and {Souchay, J.} and {Spagna, A.} and {Spina, L.} and {Spoto, F.} and {Steele, I. A.} and {Steidelm{\"u}ller, H.} and {Stephenson, C. A.} and {S{\"u}veges, M.} and {Surdej, J.} and {Szabados, L.} and {Szegedi-Elek, E.} and {Taris, F.} and {Taylor, M. B.} and {Teixeira, R.} and {Tolomei, L.} and {Tonello, N.} and {Torra, F.} and {Torra, J.} and {Torralba Elipe, G.} and {Trabucchi, M.} and {Tsounis, A. T.} and {Turon, C.} and {Ulla, A.} and {Unger, N.} and {Vaillant, M. V.} and {van Dillen, E.} and {van Reeven, W.} and {Vanel, O.} and {Vecchiato, A.} and {Viala, Y.} and {Vicente, D.} and {Voutsinas, S.} and {Weiler, M.} and {Wevers, T.} and {Wyrzykowski, {\L}.} and {Yoldas, A.} and {Yvard, P.} and {Zhao, H.} and {Zorec, J.} and {Zucker, S.} and {Zwitter, T.}},
	doi = {10.1051/0004-6361/202243940},
	journal = {A\&A},
	pages = {A1},
	title = {Gaia Data Release 3 - Summary of the content and survey properties},
	url = {https://doi.org/10.1051/0004-6361/202243940},
	volume = 674,
	year = 2023}

@article{Belokurov_2022,
	author = {Belokurov, Vasily and Vasiliev, Eugene and Deason, Alis J and Koposov, Sergey E and Fattahi, Azadeh and Dillamore, Adam M and Davies, Elliot Y and Grand, Robert J J},
	doi = {10.1093/mnras/stac3436},
	eprint = {https://academic.oup.com/mnras/article-pdf/518/4/6200/47918478/stac3436.pdf},
	issn = {0035-8711},
	journal = {Monthly Notices of the Royal Astronomical Society},
	month = {11},
	number = {4},
	pages = {6200-6215},
	title = {{Energy wrinkles and phase-space folds of the last major merger}},
	url = {https://doi.org/10.1093/mnras/stac3436},
	volume = {518},
	year = {2022}}

@book{Loader_1999,
	author = {Loader, Clive},
	title = {Local Regression and Likelihood},
	publisher = {Springer},
	address = {New York},
	year = {1999}
}

@article{Zhang_2025,
doi = {10.3847/2041-8213/adc261},
url = {https://doi.org/10.3847/2041-8213/adc261},
year = {2025},
month = {apr},
publisher = {The American Astronomical Society},
volume = {983},
number = {1},
pages = {L10},
author = {Zhang, HanYuan and Belokurov, Vasily and Evans, N. Wyn and Sanders, Jason L. and Lu, Yuxi(Lucy) and Cao, Chengye and Myeong, GyuChul and Dillamore, Adam M. and Kane, Sarah G. and Li, Zhao-Yu},
title = {Observational Constraints of Radial Migration in the Galactic Disk Driven by the Slowing Bar},
journal = {The Astrophysical Journal Letters}
}

@article{Zhang_2024,
	author = {Zhang, Hanyuan and Belokurov, Vasily and Evans, N Wyn and Kane, Sarah G and Sanders, Jason L},
	doi = {10.1093/mnras/stae2023},
	eprint = {https://academic.oup.com/mnras/article-pdf/533/3/3395/59007613/stae2023.pdf},
	issn = {0035-8711},
	journal = {Monthly Notices of the Royal Astronomical Society},
	month = {09},
	number = {3},
	pages = {3395-3414},
	title = {Kinematics and dynamics of the Galactic bar revealed by Gaia long-period variables},
	url = {https://doi.org/10.1093/mnras/stae2023},
	volume = {533},
	year = {2024}}

@article{Dillamore_2025,
	author = {Dillamore, Adam M and Sanders, Jason L and Belokurov, Vasily and Zhang, Hanyuan},
	doi = {10.1093/mnras/staf965},
	eprint = {https://academic.oup.com/mnras/article-pdf/541/1/214/63485382/staf965.pdf},
	issn = {0035-8711},
	journal = {Monthly Notices of the Royal Astronomical Society},
	month = {07},
	number = {1},
	pages = {214-233},
	title = {Dynamical streams in the local stellar halo},
	url = {https://doi.org/10.1093/mnras/staf965},
	volume = {541},
	year = {2025}}
\bibliographystyle{aasjournalv7}
\end{document}